\documentclass[12pt,twoside]{article}

\usepackage[T1]{fontenc}
\usepackage{tgheros}

\usepackage[super,sort,comma]{natbib}
\usepackage{amsmath}

\usepackage{fancyhdr}		%

\usepackage[section,below]{placeins}

\usepackage{graphicx}
\usepackage{float}

\makeatletter \renewcommand\@biblabel[1]{$^{#1}$} \makeatother
\newcommand{\cen}[1]{\begin{center} #1 \end{center}}


\usepackage{hyperref}
\hypersetup{ colorlinks,
    citecolor=black,
    filecolor=black,
    linkcolor=black,
    urlcolor=black
}

\usepackage{xcolor}

\definecolor{gray}{rgb}{0.6,0.6,0.6}
\definecolor{red}{rgb}{0.85,0,0}
\definecolor{green}{rgb}{0,0.85,0}
\definecolor{blue}{rgb}{0,0,0.85}
\definecolor{beige}{rgb}{0.92,0.87,0.78}
\usepackage{etoolbox}
\usepackage{needspace}

\pretocmd{\section}{\Needspace{5\baselineskip}}{}{}
\pretocmd{\subsection}{\Needspace{4\baselineskip}}{}{}
\pretocmd{\subsubsection}{\Needspace{4\baselineskip}}{}{}
\AtBeginEnvironment{thebibliography}{%
  \interlinepenalty=10000
}

\usepackage[all]{hypcap}    %

\usepackage{booktabs,longtable,array}
\usepackage{microtype}

\hypersetup{pdfauthor={Xianghuan He, Changyu Sun, Yao Hao, Robert P. Thomen, Andy N. Wiles, Gregory B. Biedermann, Brian W. Pogue, Rongxiao Zhang},pdftitle={Patient-CT-based Monte Carlo generation and evaluation of paired dose and local Cherenkov data}}
\renewenvironment{abstract}{\par\fontsize{10}{11.8}\selectfont\noindent}{\par}
\begin{document}
\cen{\sf{\Large\bfseries Patient-CT-based Monte Carlo generation and evaluation of paired dose and local Cherenkov data}}
\pagestyle{plain}

\begingroup\setlength{\parskip}{0pt}
\begin{center}
{\normalsize\bfseries \mbox{Xianghuan He\textsuperscript{1}}, \mbox{Changyu Sun\textsuperscript{1,3}}, \mbox{Yao Hao\textsuperscript{2}}, \mbox{Robert P. Thomen\textsuperscript{1,3}},\\[2pt]\mbox{Andy N. Wiles\textsuperscript{4}}, \mbox{Gregory B. Biedermann\textsuperscript{4}}, \mbox{Brian W. Pogue\textsuperscript{5}}, \mbox{Rongxiao Zhang\textsuperscript{4,*}}}\par\medskip
\fontsize{10}{11}\selectfont
\textsuperscript{1}Department of Chemical and Biomedical Engineering, College of Engineering, University of Missouri, Columbia, Missouri, United States.\par
\textsuperscript{2}Division of Medical Physics, Department of Radiation Oncology, Washington University School of Medicine, St. Louis, Missouri, United States.\par
\textsuperscript{3}Department of Radiology, School of Medicine,\\University of Missouri, Columbia, Missouri, United States.\par
\textsuperscript{4}Department of Radiation Oncology, School of Medicine,\\University of Missouri, Columbia, Missouri, United States.\par
\textsuperscript{5}Thayer School of Engineering, Dartmouth College, Hanover, New Hampshire, United States.\par
\smallskip\textsuperscript{*}Corresponding author: Rongxiao Zhang, \href{mailto:rongxiao.zhang@health.missouri.edu}{rongxiao.zhang@health.missouri.edu}
\end{center}
\begin{abstract}\textbf{Abstract}\par\smallskip

\noindent\textbf{Background:}  Cherenkov imaging offers  real-time optical  monitoring of radiotherapy (RT) delivery, but using Cherenkov information for dose assessment requires an understanding of the dose--Cherenkov relationship under patient-specific anatomical and treatment conditions. The first stage of this relationship, local photon creation relative to local dose, has been characterized in water.
In patient anatomy it also depends on tissue density, composition, and refractive index, and it has not been established for clinical treatment plans.\\
\textbf{Purpose:} To develop and evaluate a computed tomography (CT)-based Monte Carlo (MC) method for generating paired dose and local Cherenkov distributions under clinical treatment plans, and  to determine where local Cherenkov creation follows dose in heterogeneous patient  anatomy and where it does not.\\
\textbf{Methods:} CT-derived density and material composition were combined with plan-driven Geant4  transport. A water-like refractive index was assigned to all tissue classes and  a refractive index of 1 to air. Dose and local Cherenkov creation counts were scored in the same particle histories on  the treatment planning system (TPS) dose grid for prostate 10 MV and lung 6 MV flattening-filter-free (FFF) stereotactic arc plans.  The TPS dose was calculated with the Anisotropic Analytical Algorithm (AAA). TPS--MC dose agreement and dose--Cherenkov correspondence were assessed using independently normalized distributions, profiles, regional volume histograms, and full-volume three-dimensional (3D) gamma analysis (global 3\%/3 mm; 10\% threshold). Five  realizations of  the lung plan  with distinct random seeds and the same phase-space  records were used to  estimate statistical precision.\\
\textbf{Results:} Full-volume  TPS--MC and dose--Cherenkov 3D gamma passing rates were 97.39\% and 99.87\% for prostate, versus  87.02\% and  63.47\% for lung.
The  lung TPS--MC rate was  79.87\% in the lungs and  94.71\% in the rest of the body, consistent with the overestimation of dose by AAA in low-density lung.
In the lung case, the dose--Cherenkov passing rate was  96.36\%  in the  body region excluding the  lungs, but  32.14\% in the lungs and  40.40\% in the planning target volume (PTV).
Scoring cells assigned entirely to the  air class  (CT number below -950 Hounsfield units) received dose and created no photons.
 Voxels with no recorded photons made up 50\% of the lung voxels and  24\% of the PTV voxels above the 10\% dose threshold. For the  five-realization mean, median voxelwise relative standard errors  in the lung  PTV were 1.60\% for dose and 1.79\% for photon counts.\\
\textbf{Conclusions:} With a uniform tissue refractive index, local Cherenkov creation followed dose across soft tissue and bone despite density heterogeneity.
In aerated lung the two decoupled, because energy is deposited in air while no light is created there.
Relating local Cherenkov creation to dose in the lungs therefore requires the CT-derived air distribution. The  framework  generates plan-specific paired dose and local Cherenkov  data in patient anatomy, which provide the source term for optical transport modeling and  a basis for  developing methods to predict dose from local Cherenkov data.
\end{abstract}\endgroup

\newpage

\pagestyle{fancy}

\section{Introduction}
Cherenkov imaging offers a potential approach for monitoring radiation delivery during radiotherapy  (RT),\cite{Hachadorian2020BreastCherenkov} and its quantitative use rests on the link between Cherenkov emission and absorbed dose.
Both arise from the same charged-particle tracks. Previous Monte Carlo (MC) studies  in homogeneous phantoms, such as water  phantoms, have shown that emission is proportional to dose  as long as the  charged-particle energy spectrum is constant.\cite{Glaser2014CherenkovDose,Zlateva2019Formalism} Our previous Geant4 framework generated  paired dose and local Cherenkov distributions from radiotherapy datasets in a water-equivalent phantom for fixed-field plans and a volumetric modulated arc therapy (VMAT)  plan, and showed that the two separate at field edges and with depth for a flattening-filter-free (FFF) beam.\cite{PreviousFrameworkManuscript} Patient anatomy adds a further variable.
Density, elemental composition, and refractive index change from voxel to voxel, and each acts differently on energy deposition and on light creation.
Whether local Cherenkov creation still follows dose inside the patient under a clinical plan, and where it stops doing so, determines how a Cherenkov signal can be converted to dose.
Answering this  requires the two quantities to  be generated together in computed tomography (CT)-derived  patient anatomy.

 Spatially varying density and elemental  composition can be represented in  MC simulations through CT-based material assignment.\cite{Schneider1996Calibration,Schneider2000Tissue,Vanderstraeten2007CT} These  properties affect particle transport, energy deposition, and the mass used to calculate dose.
Local Cherenkov creation also depends on charged-particle energies and the assigned refractive index, so its correspondence with dose may differ from that observed in water.  CT information has so far been used to calibrate surface Cherenkov images toward dose  in breast RT\cite{Hachadorian2020BreastCherenkov} and, combined with MC simulation, to  study Cherenkov light in radionuclide therapy of the  thyroid.\cite{Dubal2022ThyroidCherenkov} To our knowledge, the three-dimensional correspondence between dose and  local Cherenkov creation has not been reported for external-beam treatment plans in patient anatomy.

\begin{figure}[!htbp]
\centering

\makebox[\textwidth][c]{%
\includegraphics[width=1.10\textwidth]{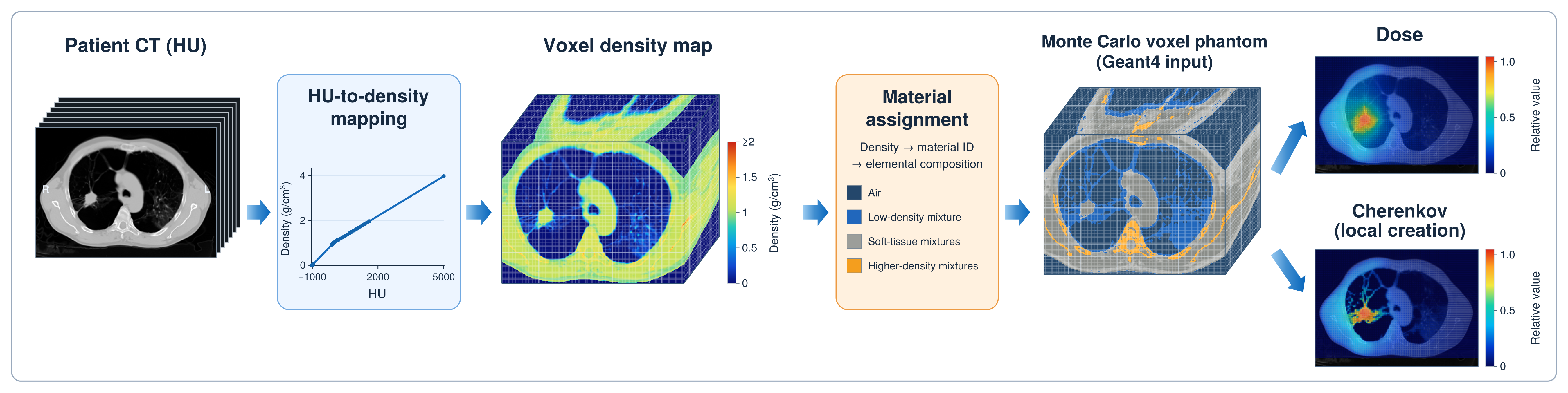}}
\caption{ Overview of CT-based phantom construction and paired
dose--Cherenkov data generation, illustrated with patient CT data and corresponding Monte Carlo
results from the lung case studied here. From left to right, the workflow shows the
conversion of CT images into voxel density and material maps for
constructing the heterogeneous phantom. The density and phantom renderings
show the same selected contiguous CT slab. The right panels
show normalized dose and
local Cherenkov photon-count distributions simulated under the 
corresponding RT plan.}
\label{fig:workflow}
\end{figure}

In this study, we extended our previous Geant4 framework from a water phantom to heterogeneous voxel phantoms constructed from patient CT images.
Figure \ref{fig:workflow} summarizes the CT conversion and paired-data generation.  The framework generates paired dose and local Cherenkov distributions on a common spatial grid under the corresponding RT plans.

We evaluated the framework using prostate and lung RT  plans, chosen to  span bone and aerated lung, to assess the framework's ability to represent heterogeneous tissue densities and material compositions and to characterize dose--Cherenkov correspondence in the CT-derived phantoms.
Simulated dose was compared with treatment planning system (TPS)-exported Digital Imaging and Communications in Medicine (DICOM) RT Dose (RTDOSE; denoted RD) to assess relative spatial agreement, while paired dose and local Cherenkov distributions were compared across anatomical regions.  Regions where the two diverged were traced to the CT-derived material and optical  assignments. Repeated simulations and numerical sensitivity analyses assessed statistical precision and the influence of transport settings.  The resulting data identify where a Cherenkov signal can be read as dose and where anatomy-specific correction is needed.
They also provide the  source term for optical transport modeling and  reference data for developing and evaluating methods  that predict dose from  Cherenkov  data.

\section{Materials and methods}

\subsection{\texorpdfstring{ Simulation framework and 
scoring}{Simulation framework and scoring}}

We perform Monte Carlo simulations with a Geant4-based linear accelerator (linac) framework.\cite{Agostinelli2003Geant4} Delivery simulation and paired scoring follow our previous work.\cite{PreviousFrameworkManuscript}  The DICOM RT Plan (RTPLAN) provides the delivery settings, and the RT Structure Set (RTSTRUCT) provides the BODY, target, and organ contours.
RD provides the reference dose and defines the scoring grid.
Figure \ref{fig:workflow} shows the workflow, and Table \ref{tab:water_ct} compares the water and patient CT phantoms.

Incident particles are sampled from  the phase-space  source summarized in Table \ref{tab:mc_methods}, which  represents transport through the upstream accelerator components. The framework constructs the delivery geometry from the RTPLAN jaw openings, multileaf collimator (MLC) leaf positions, and gantry and collimator angles, and aligns it with the patient CT. Each arc is divided into delivery segments between adjacent control points, with each segment simulated using the fixed geometry of its starting control point. Source records are allocated to these segments according to the planned delivery weights, and particles are transported through the jaws and MLC into the phantom.\cite{PreviousFrameworkManuscript}

 Table \ref{tab:mc_methods} summarizes the Monte Carlo settings using  selected items from the  TG-268 reporting template.\cite{Sechopoulos2018TG268} Energy deposition and Cherenkov creation are recorded in the same transport histories to provide paired data for the dose--Cherenkov  comparison.

For paired scoring, energy deposition and local Cherenkov photon counts are accumulated on the native RD grid in patient coordinates, with photons assigned to cells according to their creation positions. For each scoring cell, deposited energy is summed across delivery segments and arcs and divided by the cell mass to obtain absorbed  dose to the assigned medium. The cell mass is calculated from the final CT voxel densities and their exact overlap volumes with that cell.  

\begin{table}[!htbp]
\centering
\caption{Key changes from the water-phantom model to patient CT.
Both models score dose and local Cherenkov creation.}
\label{tab:water_ct}
\begingroup
\small\setlength{\baselineskip}{12pt}\setlength{\tabcolsep}{4pt}
\renewcommand{\arraystretch}{1.2}
\begin{tabular}{p{2.4cm}p{4.15cm}p{8.7cm}}
\toprule
Component & Water phantom & Patient CT\\
\midrule
Geometry & Phantom contour & Patient anatomy\cite{DICOM_ImagePlane,Geant4_MaterialPhantom1132}\\
Density & Water region: $1.0\,\mathrm{g/cm^{3}}$ & Spatially varying, HU-derived\cite{GAMOS70Tables}\\
Composition & Water inside BODY; air outside & HU $\rightarrow$ density $\rightarrow$ 25 material classes\cite{GAMOS70Tables}\\
Scoring mass & From water density & Integrated from CT densities\\
\bottomrule
\end{tabular}
\endgroup
\par\vspace{6pt}
\end{table}

\begin{table}[!htbp]
\centering
\caption{Selected Monte Carlo settings, adapted from TG-268.\cite{Sechopoulos2018TG268} Source counts are per treatment plan.}
\label{tab:mc_methods}
\begingroup\small\setlength{\baselineskip}{12pt}
\setlength{\tabcolsep}{4pt}\renewcommand{\arraystretch}{1.2}
\begin{tabular}{@{}>{\raggedright\arraybackslash}p{1.1cm}>{\raggedright\arraybackslash}p{2.8cm}>{\raggedright\arraybackslash}p{9.5cm}>{\raggedright\arraybackslash}p{1.95cm}@{}}\toprule
Item no. & Method & Setting & Reference \\\midrule
2, 3 & Software & Geant4 11.3.2, multithreaded. & \cite{Agostinelli2003Geant4} \\
8 & Phase-space source & Varian TrueBeam v2 IAEA files: 6 MV FFF (lung), 10 MV FFF (prostate). & \cite{Constantin2011TrueBeam} \\
10 & Transport & FTFP-BERT; standard electromagnetic physics, option 3. Range cut: 0.01 mm. Electron and positron step control: $(0.20,0.10\ \mathrm{mm})$. Optical transport enabled. & \cite{PreviousFrameworkManuscript,Geant4_ProductionCuts,Rodrigues2015TrueBeamElectron,Bonfrate2025FLASHMinibeam,Geant4_EnergyLoss} \\
11 & Variance reduction & None reported in source headers. Each phase-space record used once per treatment plan. & Source headers \\
12 & Scoring & Absorbed dose and local Cherenkov counts. Cell sizes: $2.5\times2.5\times2$ mm (lung), $1.5\times1.5\times2$ mm (prostate). & \cite{PreviousFrameworkManuscript} \\
13, 18 & Records and precision & Lung: 2,130,066,132. Prostate: 2,109,615,463. Statistical precision: Table~\ref{tab:repeat_uncertainty}. & This study \\
14 & Uncertainty & Five equal-budget repeats of the lung plan. Relative SD: $\frac{s}{\bar{x}}$; relative SE of the mean: $\frac{s}{\sqrt{5}\,\bar{x}}$, before filtering and normalization. Here $s$ is the sample SD and $\bar{x}$ the mean. & This study \\
15, 16 & Postprocessing & Adaptive median filter: $5\times5\times5$, $K=10\%$ of each field maximum. Normalization: each field's mean in a common sphere (radius 0.5 cm) at the RD maximum. Global 3D gamma: 3\% and 3 mm; 10\% reference-maximum threshold. & \cite{PreviousFrameworkManuscript,Low1998Gamma} \\
\bottomrule\end{tabular}
\endgroup
\vspace{8pt}
\end{table}

\subsection{CT-based phantom construction}

To construct the voxel phantom, CT slices are first ordered using DICOM patient coordinates.
The voxel geometry is constructed using the positions, spacing, and orientations recorded in the DICOM CT images.\cite{DICOM_ImagePlane} The stored pixel values $S$ are then converted to CT numbers $H$ in  Hounsfield units (HU) using each slice's rescale slope $m$ and intercept $b$\cite{DICOM_CT}:
\begin{equation}
H=mS+b.
\end{equation}

\begin{figure}[!htbp]
\centering
\includegraphics[width=\textwidth]{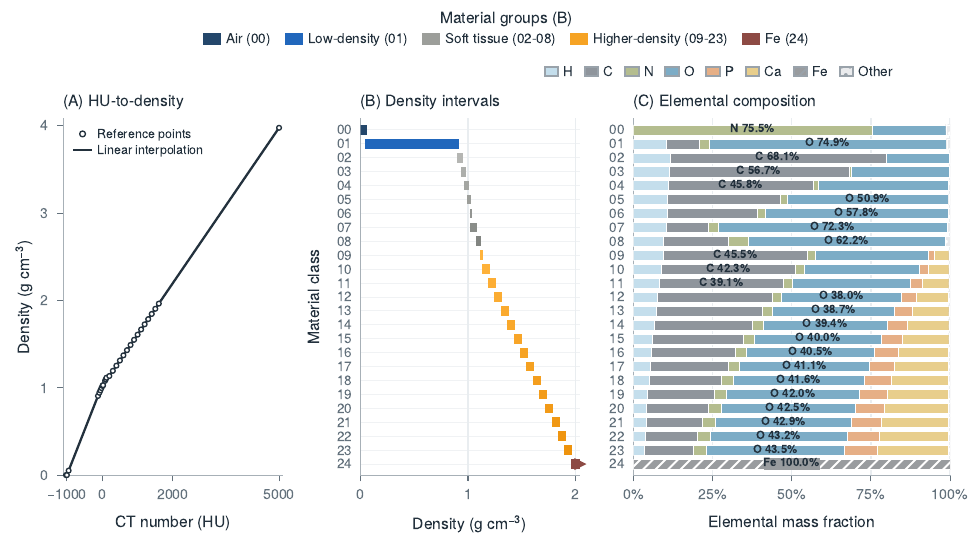}
\caption{HU-to-density mapping and reference materials before density averaging and BODY override. (A) Open circles mark the 29 HU--density reference points; the solid line shows piecewise linear interpolation. (B) Density intervals for the 25 classes, including the lower bound and excluding the upper bound. (C) Elemental mass fractions summing to 100\% per class; bold labels identify the largest fraction. Other comprises Na, Mg, S, Cl, Ar, and K. Colors in (B) identify material groups; colors in (C) identify elements. Class IDs do not identify organs. See Table~\ref{tab:hu_density} for numerical details.}
\label{fig:material_mapping}
\end{figure}

Both mass density and elemental composition are required to define the voxel phantom as a heterogeneous medium for particle transport.
The HU values provide the input for density assignment, as illustrated in Figure \ref{fig:material_mapping}A.
They are mapped to density by piecewise linear interpolation between reference points, each specifying an HU--density pair.  The reference relationship follows the Schneider tables and GAMOS conversion methods.\cite{Schneider2000Tissue,GAMOS70Tables}

Each voxel is then assigned one of 25 reference materials by locating its interpolated density within the intervals in Figure \ref{fig:material_mapping}B.
Selecting a class assigns its reference elemental composition to the voxel.
The elemental mass fractions of these materials are shown in Figure \ref{fig:material_mapping}C, with the same class indices linking the two panels.  Voxels in the same material class share the same elemental mass fractions, but their densities can vary with HU.  The complete HU--density reference points, material identifiers, density intervals, and elemental mass fractions are provided in Table \ref{tab:hu_density}.

Within each material class, voxel densities are grouped into bins to retain fine density variation
while allowing Geant4 materials to be reused. The phantom is then restricted to the patient BODY region
using
the RTSTRUCT BODY mask. Outside BODY, both
material and density are replaced by 
air; the couch and immobilization structures outside this mask are consequently
omitted. The assigned materials and CT voxel geometry are
used to construct the phantom in
Geant4.\cite{Geant4_MaterialPhantom1132} 

Optical properties are assigned separately from density and elemental composition to model Cherenkov production and optical transport.
Both CT models use the same material-to-optical-profile assignments.
Material classes 1--23 receive  the water refractive-index table  of the Geant4 OpNovice example ($n=1.3435$ to 1.3608 for photon energies of 2.034 to 4.136 eV, about 300 to 610 nm),\cite{Geant4_OpNovice1132} which also defines the spectral band of the scored photon counts. Air (class 0) has refractive index 1, while the high-density Fe class has no emitting optical profile. The air assignment is exact for 6 and 10 MV beams, because the electron Cherenkov threshold in air (n $\approx$ 1.0003) is about 21 MeV. These optical properties are reference model inputs and are not inferred from HU.
Optical transport is included in the simulation, but, as in our previous work,\cite{PreviousFrameworkManuscript} the present analysis uses only photon creation positions to characterize local Cherenkov creation; propagated photon distributions, surface emission, and detector signals are outside the scope of this analysis.

\subsection{Patient cases and simulation settings}

We applied this CT-based workflow to two stereotactic body radiotherapy (SBRT) cases, prostate and lung. This study was exempt from institutional review board (IRB) review. The patient datasets used in this study were de-identified. The prostate case provides a pelvic setting with soft tissues, fluid within the bladder, and bony structures. The lung case includes air-containing regions, providing a setting to examine local dose--Cherenkov differences associated with the different optical properties assigned to tissue and air.  

The prostate and lung plans use 10 and 6 MV  FFF beams, denoted 10FFF and 6FFF, respectively. The prostate case uses multiple treatment arcs, whereas the lung case uses a single arc; Table \ref{tab:cases} summarizes their beam qualities, delivery segments, and CT and scoring grids.  The phase-space record counts per treatment plan are given in Table \ref{tab:mc_methods}. For both cases, the  corresponding RD was calculated with the Anisotropic Analytical Algorithm (AAA) in Eclipse (Varian Medical Systems, Palo Alto, CA) and provides the TPS reference dose.\cite{DICOM_RTDose} For prostate, this reference is obtained by summing the beam-level RD arrays after applying the DICOM dose scaling factors, whereas the lung case uses a plan-level RD. Setup beams are excluded from the simulations.

\begin{table}[!htbp]
\centering
\caption{Patient cases and simulation settings.
CT spacing is approximately $1.27\times1.27\times2$~mm in both cases.}
\label{tab:cases}
\begingroup\small\setlength{\baselineskip}{12pt}
\setlength{\tabcolsep}{4pt}\renewcommand{\arraystretch}{1.15}
\begin{tabular}{p{4.1cm}p{5.3cm}p{5.3cm}}\toprule
Item & Prostate & Lung \\
\midrule
Beam quality / arcs & 10FFF / 3 & 6FFF / 1 \\
Delivery segments & 537 & 99 \\
\addlinespace[3pt]
CT grid (XYZ) & $512\times512\times262$ & $512\times512\times159$ \\
Scoring grid (XYZ) & $281\times201\times262$& $166\times112\times159$\\
\bottomrule\end{tabular}

\endgroup
\end{table}

\subsection{Data evaluation and analysis}

\subsubsection{\texorpdfstring{Full-volume and regional comparisons}{Full-volume and regional comparisons}}

 Two comparisons are made within the patient-specific CT  phantoms: the simulated dose  against the corresponding  RD, and local Cherenkov  creation against the simulated dose. These comparisons are performed over the full volume and within targets and anatomical structures defined by RTSTRUCT.
In figures and tables, Dose denotes MC dose, and Cherenkov denotes local photon creation counts.

For the three-dimensional (3D) comparisons, the RD, simulated dose, and local Cherenkov distributions are each normalized by their own mean within  the common reference region of interest  (ROI) specified in Table \ref{tab:mc_methods}. The same physical ROI is  used for all three distributions.

Spatial agreement between normalized distributions is quantified using the gamma index, which combines distribution differences and spatial distance.\cite{Low1998Gamma} The full-volume 3D gamma  criteria are listed in Table \ref{tab:mc_methods}. RD is the reference for RD--Dose, and MC dose is the reference for Dose--Cherenkov.

 Dose--Cherenkov gamma is interpreted as a relative spatial-shape comparison.

The prostate analysis includes  planning target volume (PTV),  bladder, rectum, and BODY, while the lung analysis includes  PTV, lung, right lung, BODY, and BODY minus lung.
Here, lung denotes both lungs combined, and BODY minus lung denotes the BODY region excluding both lungs, allowing lung and the remaining tissues within BODY to be examined separately.

Within these structures, cumulative dose--volume histograms (DVHs) compare RD and MC dose, and Cherenkov--volume histograms (CVHs) describe local Cherenkov creation.
The DVHs and CVHs give the cumulative volume percentages with normalized dose and normalized photon count at least equal to a specified threshold, respectively.
The complete RTSTRUCT masks, including zero-valued cells, enter the denominator without applying the gamma evaluation threshold.
Each distribution retains its case-wide reference-sphere normalization,  with no additional scaling within individual structures.

\subsubsection{\texorpdfstring{Local spatial comparisons}{Local spatial comparisons}}

Representative X--Y slices and one-dimensional profiles are used to examine local spatial agreement and identify regions of discrepancy, with CT anatomy and RTSTRUCT contours locating the targets and neighboring organs.
The  prostate and lung target slices are each selected at the largest  gross tumor volume (GTV) cross-section.
For these displays, each planar distribution is normalized to its mean within a circular ROI with a radius of 0.5 cm, centered at the maximum of that distribution; the centers may differ across distributions, and no additional organ-specific normalization is applied.
The independently calculated representative-plane two-dimensional (2D) gamma maps use a global 3\%/3 mm criterion on native-grid offsets within 3 mm, with a reference-maximum threshold of 10\%.
The plane-level normalization therefore differs from the common-sphere normalization used for the three-dimensional comparisons.

For the main patient comparisons, profiles of RD, MC dose, and local Cherenkov creation counts are extracted along the patient X,
Y, and Z directions through the RD maximum. These profiles retain the
three-dimensional normalization, without further normalization along individual
sampling lines. Difference profiles are calculated as RD minus MC dose and local Cherenkov creation counts
minus MC dose in normalized units to identify the location and magnitude of local deviations.

For the lung case,  regions with marked dose--Cherenkov  differences are  examined further. Along a common sampling line, the dose and local Cherenkov  profiles, with the common-sphere normalization, are compared with the air-material volume fraction in the same scoring cells to examine the spatial correspondence between local differences and CT-derived material assignments.

To examine the dose--Cherenkov relationship across tissue densities, the ratio of normalized local Cherenkov photon counts to normalized MC dose was compared across 0.1~g~cm$^{-3}$ density bins in both cases. The analysis used the same reference-sphere normalization as the three-dimensional comparisons and included BODY voxels with RD at least 10\% of the case-wide maximum, excluding voxels containing air or other non-emitting material.

\subsubsection{\texorpdfstring{Statistical precision and sensitivity analysis}{Statistical precision and sensitivity analysis}}

Statistical precision was assessed using five equal-budget realizations of the lung
CT phantom and RT plan with the same phase-space source and transport
settings but distinct segment seed pairs. 
Voxelwise relative standard errors (SEs) of the mean were estimated across the five
realizations using per-source-record dose and local Cherenkov creation counts, without independent ROI
normalization. Regional estimates were calculated for the mean dose in the PTV and  lung.

Transport sensitivity was assessed in the lung case by varying the production range cut and the
ionization StepFunction for electrons and positrons in separate
simulations. Each changed setting used the same source
budget and segment seeds as the baseline, with the CT phantom
and RT plan held fixed. Changes in deposited energy, local 
Cherenkov counts, and normalized distributions were
compared with the baseline.

\section{Results}

\subsection{\texorpdfstring{ Dose agreement and dose--Cherenkov comparison }{Dose agreement and dose--Cherenkov comparison}}

\begin{figure}[!htbp]\centering
\includegraphics[width=\textwidth]{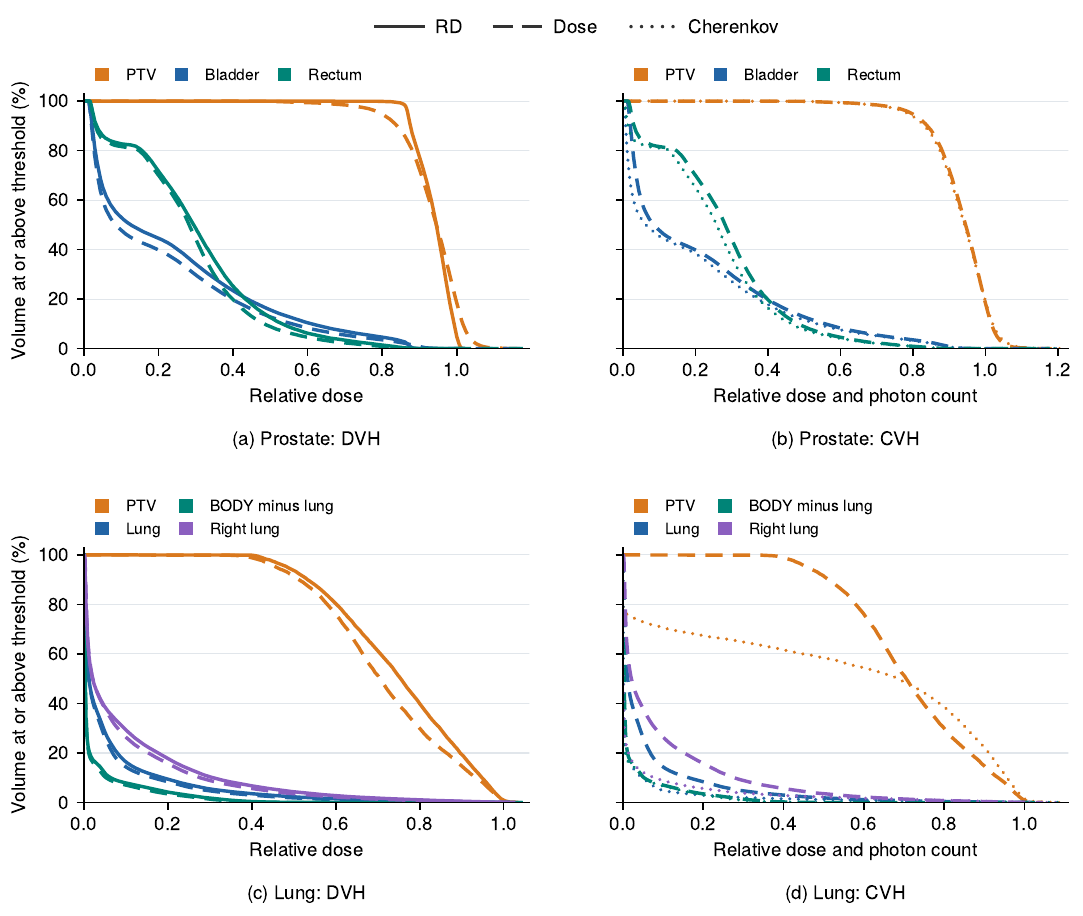}
\caption{Cumulative dose--volume histograms (DVHs) and Cherenkov--volume histograms (CVHs) for the prostate and lung cases. Panels (a,c) compare RD and MC DVHs; panels (b,d) compare local Cherenkov CVHs with the corresponding MC DVHs. Colors identify RTSTRUCT regions; solid, long-dashed, and dotted lines denote RD, MC dose, and local Cherenkov creation counts, respectively. Each field is normalized. BODY minus lung refers to the body region excluding both lungs.}
\label{fig:volume_histograms}
\end{figure}

 In the prostate case, the  MC and RD DVHs were close for  the bladder and rectum, with a small shift of the MC curves toward lower dose, while the MC PTV curve was broader than RD, with a lower shoulder and a longer high-dose tail (Figure \ref{fig:volume_histograms}(a)). The PTV mean and median agreed within 0.6\%, but the ratio of RD to MC PTV D95 was 1.09 (Table \ref{tab:normalization_comparison}). The local Cherenkov CVHs  closely followed the corresponding MC DVHs, with nearly overlapping PTV curves and similar overall shapes in the bladder and rectum (Figure \ref{fig:volume_histograms}(b)).

In the lung case,  the  MC and RD DVHs showed similar overall distributions  in lung, right lung, and BODY minus lung, while the MC PTV curve lay below RD (Figure  \ref{fig:volume_histograms}(c)), with a mean PTV difference of -3.19\% of the RD peak (Table \ref{tab:normalization_comparison}). The local Cherenkov  CVHs separated from the MC  DVHs in the  PTV, lung, and right lung (Figure  \ref{fig:volume_histograms}(d));  24\% of the PTV voxels recorded no photons. The Cherenkov and MC-dose curves  remained closely aligned in BODY minus  lung.

 The full-volume RD--Dose passing rates were 97.39\% for prostate and  87.02\% for  lung (Table \ref{tab:patient_gamma}).
In prostate, all regional RD--Dose passing rates exceeded 95\%. Within the lung case, RD--Dose passing rates were  about 80\% in the PTV and lung  and  94.71\% in BODY minus lung.

 The Dose--Cherenkov gamma comparison also showed closer agreement in prostate than in lung.
In prostate, full-volume and regional passing rates all exceeded  99.4\%, including regions that contain bone. In lung,  the passing  rate was  40.40\% in the PTV and   32.14\% in  lung, compared with  96.36\% in BODY minus lung.
These differences are examined further using slices and profiles in Section \ref{sec:results_spatial}, with  the lung regions analyzed in the Discussion (Section \ref{sec:discussion_lung}, Figure \ref{fig:lung_air_dark_regions}).

\begin{table}[!htbp]
\centering
\caption{3D gamma passing rates (\%) for normalized RD--Dose and Dose--Cherenkov comparisons over the full volume and within anatomical regions, using global 3\%/3~mm criteria. RD and MC dose are the respective reference distributions, with a 10\% threshold relative to each reference maximum. BODY minus lung refers to the body region excluding both lungs.}\label{tab:patient_gamma}
\begingroup\small\setlength{\baselineskip}{12pt}
\setlength{\tabcolsep}{4pt}\renewcommand{\arraystretch}{1.15}
\begin{tabular}{llrr}\toprule
Case & Region & RD--Dose & Dose--Cherenkov \\
\midrule
Prostate & Full volume & 97.39 & 99.87 \\
Prostate & BODY & 97.40 & 99.88 \\

Prostate & PTV & 96.85 & 99.52 \\
Prostate & Bladder & 98.69 & 99.50 \\
Prostate & Rectum & 95.44 & 99.83 \\
\midrule
Lung & Full volume &  87.02 &  63.47 \\
Lung & BODY &  87.04 &  63.51 \\
Lung & PTV &  80.12 &  40.40 \\
Lung & Lung  &  79.87 &  32.14 \\
Lung & BODY minus lung &  94.71 &  96.36 \\
\bottomrule\end{tabular}
\endgroup
\end{table}

\subsection{\texorpdfstring{ Spatial features and local differences}{Spatial features and local differences}}
\label{sec:results_spatial}

\begin{figure}[!htbp]
\centering\includegraphics[width=\textwidth]{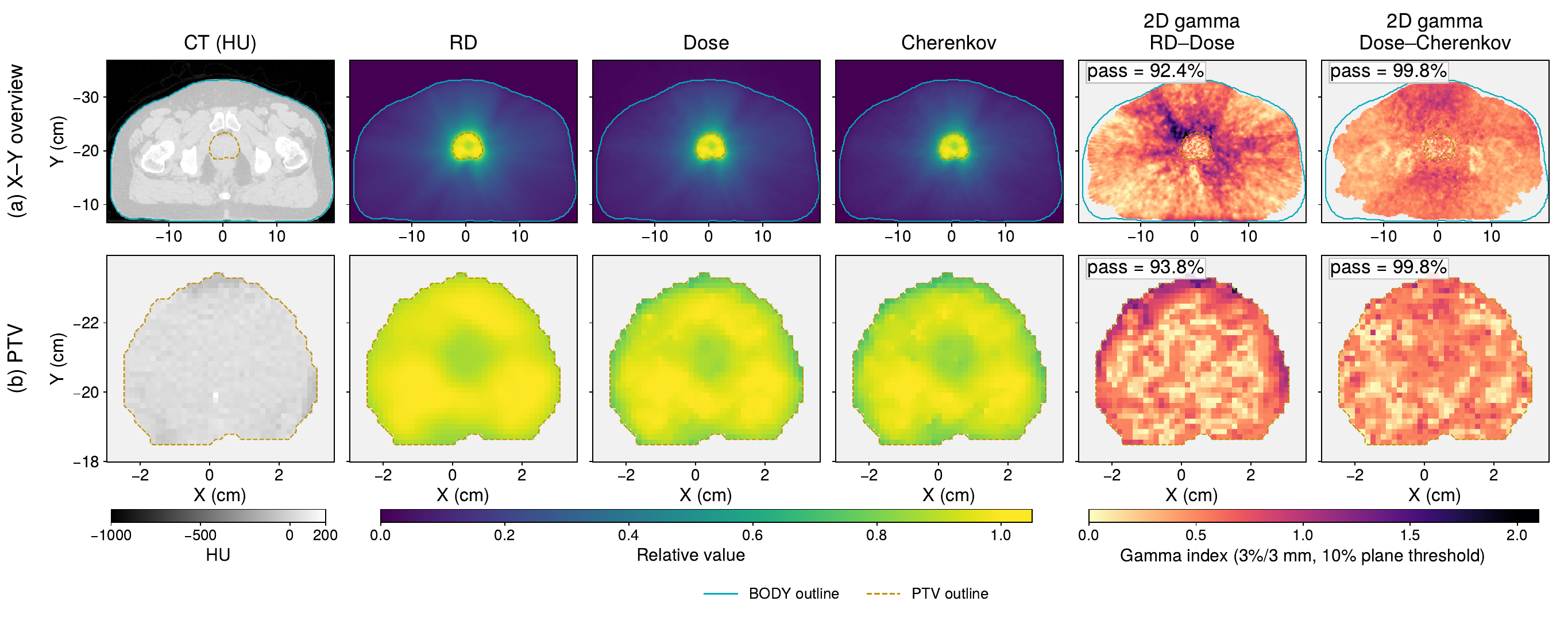}
\caption{Prostate distributions on the selected X--Y plane with the largest GTV cross-section.
Rows show (a) an  overview and (b)  PTV. Columns show CT, normalized RD, dose, Cherenkov creation counts, and the RD--Dose and Dose--Cherenkov representative-plane 2D gamma maps (3\%/3 mm, 10\% reference threshold).
In-panel percentages give the gamma passing rates for the displayed plane or region.}
\label{fig:prostate_xy}
\end{figure}

\begin{figure}[!htbp]
\centering\includegraphics[width=\textwidth]{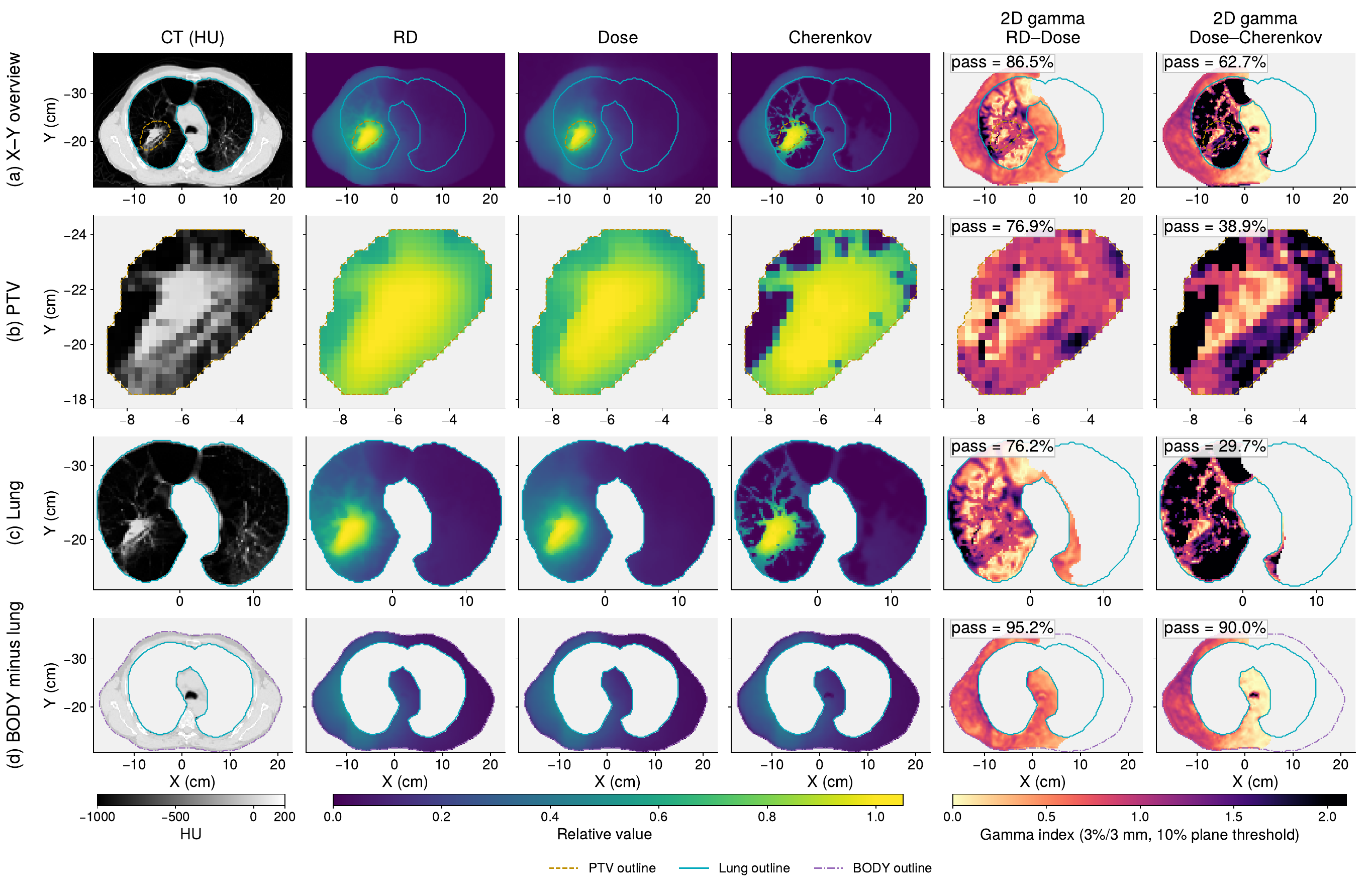}
\caption{Lung distributions on the selected X--Y plane with the largest GTV cross-section.
Rows show (a) an overview, (b)  PTV, (c)  lung, and (d)  BODY minus lung.
Columns show CT, normalized RD, dose, Cherenkov creation counts, and the RD--Dose and Dose--Cherenkov representative-plane 2D gamma maps (3\%/3 mm, 10\% reference threshold).
In-panel percentages give the gamma passing rates for the displayed plane or region.}
\label{fig:lung_xy}
\end{figure}

 On the selected X--Y  planes, both cases showed similar RD and MC high-dose regions around the targets, while local Cherenkov followed MC dose more closely in prostate than in lung (Figures \ref{fig:prostate_xy} and \ref{fig:lung_xy}).

In prostate, the local Cherenkov distribution closely followed the MC-dose distribution within the target contours and in the surrounding lower-dose regions.
Within the PTV, regions of higher and lower values occurred at similar positions in the MC-dose and Cherenkov distributions.
The RD--Dose gamma map showed more pronounced differences along portions of the PTV  boundary and in a posterior oblique sector outside the target, whereas the Dose--Cherenkov map showed closer agreement across the same  regions.

In lung, the main high-value regions in RD, MC dose, and local Cherenkov were located around the  target. The dose distributions remained relatively continuous, while local Cherenkov showed low-value and dark regions within the lung and in parts of the  PTV where dose remained nonzero.
In the enlarged  PTV view, these low-value regions were particularly evident along portions of the  PTV  margin. The same pattern extended beyond the target contours into the surrounding right lung.
The Dose--Cherenkov gamma maps showed higher gamma-index values along  this margin and in the surrounding right lung than in the central high-dose region.

\begin{figure}[!htbp]
\centering\includegraphics[width=\textwidth]{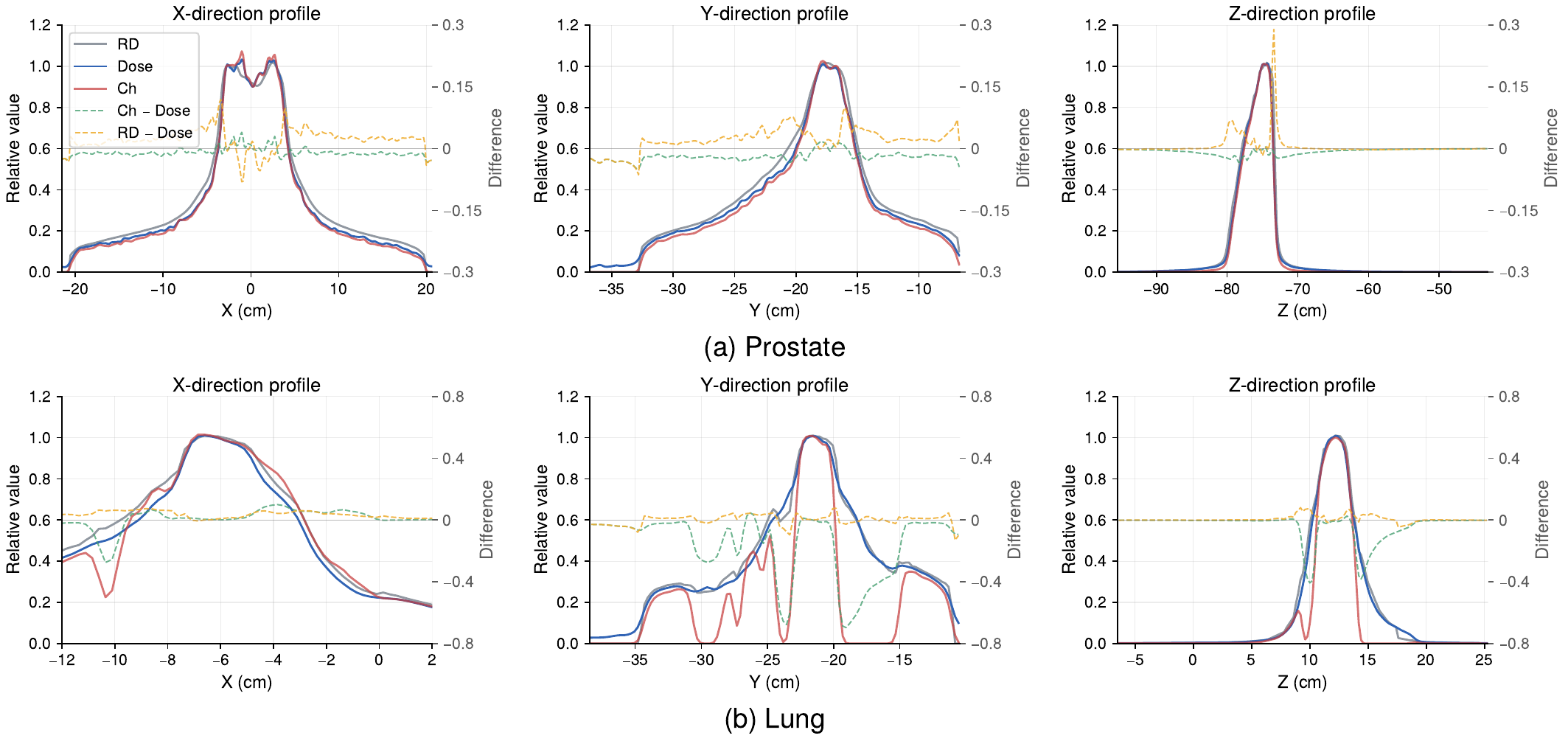}
\caption{Normalized profiles along the patient X, Y, and Z axes through the RD global maximum for (a) prostate and (b) lung. Solid lines show RD,  dose (Dose), and local Cherenkov creation counts (Ch). Dashed lines show the difference profiles, Ch minus Dose and RD minus Dose on the right axes. The lung profiles focus on the right lung, where the target is located. The X display excludes the left lung and includes a boundary margin; the Y and Z sampling lines pass through the right lung and retain their full ranges.}
\label{fig:combined_profiles}
\end{figure}

 The X, Y, and Z profiles through the  RD maximum and their difference profiles  are shown in Figure \ref{fig:combined_profiles}. In prostate, the MC-dose and local Cherenkov curves closely overlapped along all three directions, including the central peaks and the surrounding lower-dose regions.
RD--Dose differences were more apparent near steep dose gradients.
In lung, the RD, MC-dose, and local Cherenkov profiles were close around the principal high-dose peak.
Along X, Cherenkov fell below both dose curves on one side of the peak and rose slightly above MC dose on the other.
Along Y, the Cherenkov profile showed multiple dips to near zero between intervals of higher counts, while RD and MC varied more smoothly.
Along Z, Cherenkov dropped sharply on both sides of the central peak, reaching near-zero values over intervals where the dose profiles remained nonzero.
The Cherenkov-minus-dose difference profiles showed corresponding negative deviations in these intervals. 

\subsection{\texorpdfstring{Statistical precision and effects of numerical settings}{Statistical precision and effects of numerical settings}}

Statistical precision was assessed across five repeated simulations of the lung case.
Among the reported anatomical regions, the PTV had the lowest median voxelwise relative standard errors of the mean, at 1.60\% for MC dose and 1.79\% for local Cherenkov creation counts (Table \ref{tab:repeat_uncertainty}).
The medians were higher in both lung and BODY minus lung, and were consistently higher for Cherenkov than for dose in each region and dose band.
Across the BODY dose bands, both the median and 90th-percentile errors decreased as the dose level increased.

The X--Y plane through the RD global maximum showed the same overall pattern, with lower relative standard errors in the central high-dose region and higher values in the surrounding lower-dose regions (Figure \ref{fig:repeat_uncertainty}). In the Cherenkov panel, gray areas marked voxels with no local Cherenkov photons recorded in any of the five simulations. All but one of the lung voxels with zero mean photon counts (Table~\ref{tab:repeat_uncertainty}) were assigned entirely to the air class. At the regional level, the relative standard errors of the mean dose were much smaller than the voxelwise medians, at 0.043\% in PTV and 0.018\% in lung.

\begingroup
\setlength{\floatsep}{18pt}
\setlength{\intextsep}{18pt}
\setlength{\textfloatsep}{18pt}

\begin{table}[!htbp]\centering
\caption{Voxelwise relative standard errors (\%) of the mean MC dose and local Cherenkov creation counts from five simulations of the lung RT plan. The dose and Cherenkov columns give medians (90th percentiles) over positive-mean voxels; zero-mean Cherenkov voxels are counted separately. Dose thresholds and bands refer to the RD maximum. BODY minus lung excludes both lungs.}
\label{tab:repeat_uncertainty}
\begingroup\small\setlength{\baselineskip}{12pt}\setlength{\tabcolsep}{4.5pt}\renewcommand{\arraystretch}{1.2}
\begin{tabular}{lrrrr}\toprule
Region or dose band & \shortstack{Evaluated\\voxels} & Dose & \shortstack{\\Cherenkov} & \shortstack{Zero-mean\\Cherenkov voxels}\\\midrule
BODY minus lung, $\geq$10\% & 86,324 & 2.42 (4.20) & 3.46 (5.93) & 276\\
PTV, $\geq$10\% & 7,731 & 1.60 (3.00) & 1.79 (3.23) & 1,793\\
Lung, $\geq$10\% & 92,520 & 3.38 (6.39) & 3.51 (7.55) & 46,549\\
\midrule
BODY, 10--20\% & 80,721 & 3.68 (6.56) & 4.46 (7.48) & 23,585\\
BODY, 20--50\% & 85,088 & 2.40 (4.24) & 3.04 (5.07) & 20,786\\
BODY, 50--100\% & 13,035 & 1.72 (2.96) & 1.98 (3.55) & 2,454\\
\bottomrule\end{tabular}
\endgroup\end{table}

\begin{figure}[!htbp]
\centering
\includegraphics[width=\textwidth]{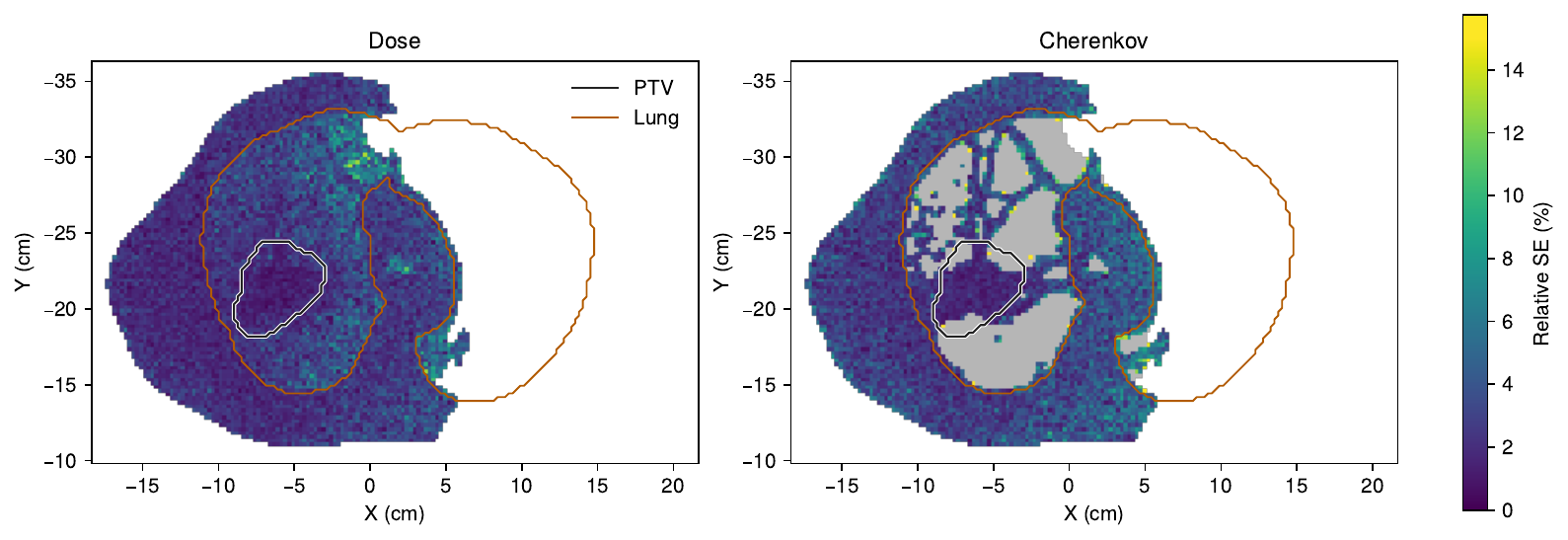}
\caption{Relative standard errors of the mean MC dose and local Cherenkov distributions from five simulations of the lung RT plan. The maps show the X--Y plane through the RD global maximum and include BODY voxels with RD dose at least 10\% of its maximum. Black and orange contours indicate PTV and lung, respectively; gray marks undefined relative standard errors at zero means. The color scale is capped at 15\%.}
\label{fig:repeat_uncertainty}
\end{figure}

\endgroup

 Increasing the production cut from 0.01 to 0.1 and 1 mm changed total deposited energy by less than 0.01\%, while local Cherenkov creation counts decreased by 2.21\% and 2.80\%, respectively (Table \ref{tab:sensitivity_cut}). The full-volume RD--Dose passing rate  changed from 87.02\% to 80.21\% at 0.1 mm and  to 90.63\% at 1  mm. In the separate StepFunction comparison, tightening the settings changed both deposited energy and local Cherenkov creation counts by less than 0.01\%,  and the RD--Dose passing  rate by less than 0.5 percentage points (Table \ref{tab:sensitivity_step}).

Because the RD--Dose gamma comparisons used normalized distributions, we also examined their dependence on the normalization reference (Table~\ref{tab:normalization_comparison}).
In prostate, PTV-mean and $D_{50}$ normalization retained PTV passing rates close to the sphere result, whereas $D_{95}$ normalization reduced PTV passing rate from 96.85\% to 48.87\% while slightly increasing full-volume passing rate.
The lung case showed a different response: PTV-mean and $D_{95}$ normalization increased both full-volume and PTV passing rates relative to the sphere result.
Lung $D_{50}$ normalization increased full-volume passing rate and slightly increased PTV passing rate.

\section{Discussion}

This study generated dose and local Cherenkov creation within the same particle histories for complete clinical plans in patient CT anatomy. The relative MC dose distributions  agreed with RD within the global 3\%/3 mm criterion over 97.39\% of the evaluated volume in  the prostate case and  87.02\% in the lung  case. The  lung difference was concentrated in the lungs and  is attributed to the  AAA reference dose  (Section \ref{sec:discussion_limitations}). These  comparisons build on our previous water-phantom study, which examined RT-plan translation, delivery geometry, and dose scoring across different field sizes, beam qualities, and VMAT  delivery,\cite{PreviousFrameworkManuscript} and  extend that evaluation to heterogeneous phantoms constructed from clinical data. The paired distributions lead to two findings on how local Cherenkov creation relates to dose  in  patient anatomy.

\subsection{\texorpdfstring{ Regional
variation in dose--Cherenkov correspondence}{Regional variation in dose--Cherenkov correspondence}}
\label{sec:discussion_lung}

\begin{figure}[!htbp]
\centering
\includegraphics[width=\textwidth]{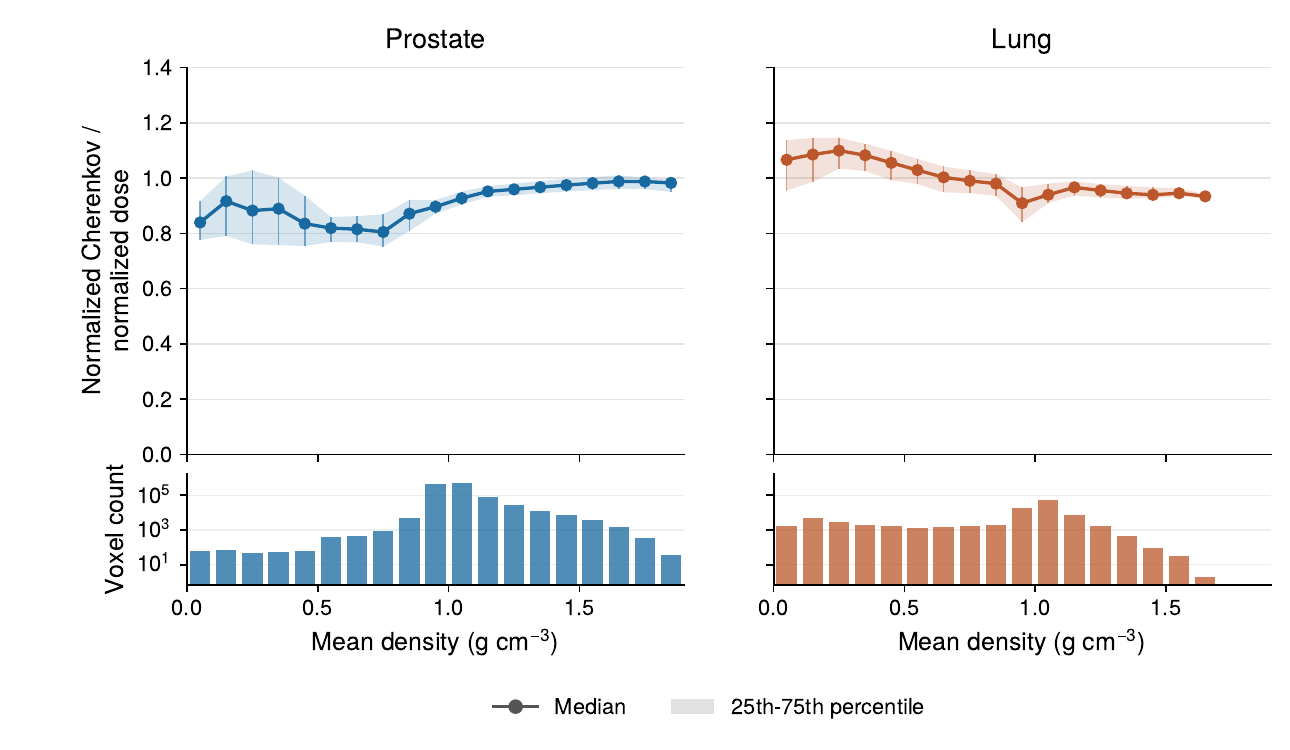}
\caption{Ratio of normalized local Cherenkov photon counts to normalized MC dose versus mean voxel density for the prostate and lung cases. Solid curves show the median values across voxels within each density bin; shading spans the 25th--75th percentiles. Lower panels show voxel counts on a logarithmic scale. Shading represents spatial variation among voxels.}
\label{fig:density_ratio}
\end{figure}

 The first finding is that local Cherenkov  creation followed dose wherever the refractive index was uniform. The prostate application showed close normalized dose--Cherenkov correspondence in the target and surrounding  organs, with passing rates above 99\% throughout the  pelvis, including bone, and  the  lung application  reached  96.36\% in BODY minus lung.  Mass density in these regions varies by about a factor of two between adipose tissue and cortical bone.
The correspondence holds because of how the  two quantities are formed.
Absorbed dose is the charged-particle fluence weighted by the mass collision stopping power.
The number of photons created per unit volume is the same fluence weighted by the Cherenkov yield per unit track length, which depends on the refractive index and  the particle velocity but not on density.
For a fixed refractive index and charged-particle spectrum, their ratio is therefore independent of density.
The proportionality established in  water\cite{Glaser2014CherenkovDose,Zlateva2019Formalism} thus carries over to heterogeneous density, and the remaining differences reflect changes in the charged-particle spectrum, as at  field edges and with depth in  the  water phantom.\cite{PreviousFrameworkManuscript} Figure \ref{fig:density_ratio} shows the ratio of normalized local Cherenkov photon counts to normalized dose across density bins for the prostate and lung cases. The relatively stable ratios within each case further support approximate proportionality between local Cherenkov photon number density and dose across tissues of different densities.

The  second finding is that this correspondence breaks in  aerated lung. Cherenkov production requires a charged particle to exceed the phase velocity of light in its assigned medium, $\beta n>1$.\cite{Geant4_OpticalProcesses} In the present model, air has $n=1$ and does not support local Cherenkov creation, although particles can deposit energy in air.  In the  lung case this was not a boundary effect.
Half of the lung voxels above the 10\% dose threshold and   24\% of the PTV voxels recorded no photon, and  the  Dose--Cherenkov passing rate fell to  32.14\% in lung and  40.40\% in the PTV while it remained  96.36\% in the rest of the body.

\begin{figure}[!htbp]
\centering
\includegraphics[width=0.88\textwidth]{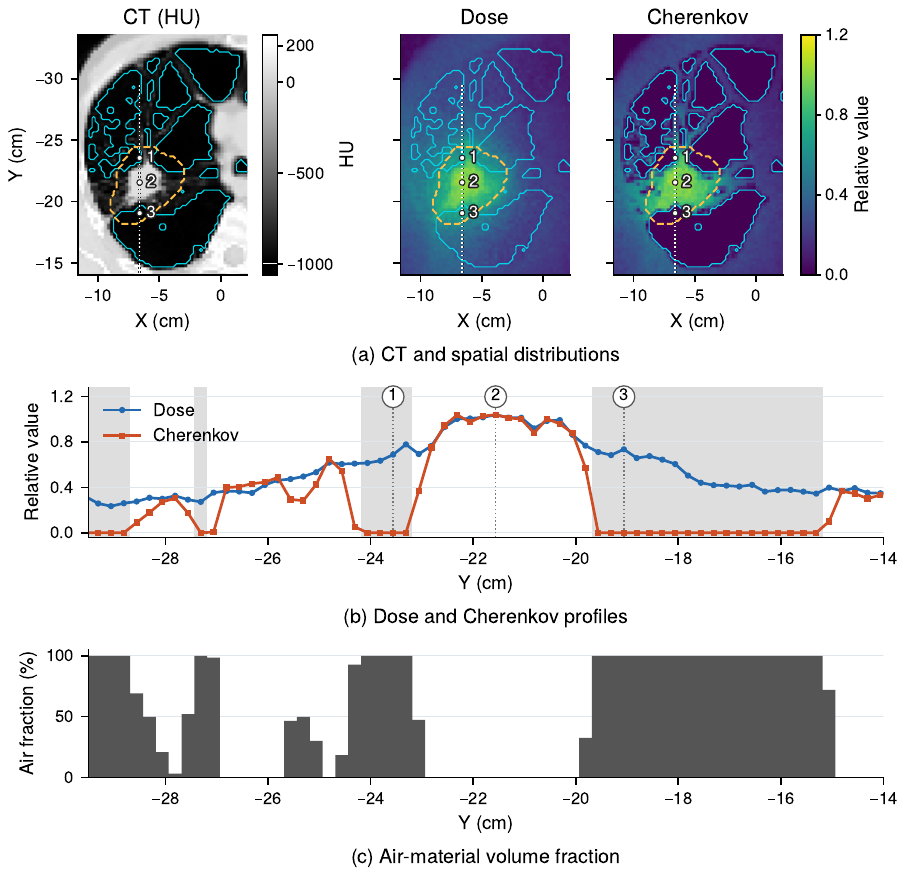}
\caption{ Dose, local Cherenkov
creation, and air-material distribution
in the lung case.
(a) CT,  dose, and  Cherenkov maps on the X--Y plane through the RD global maximum.
Cyan contours mark cells fully occupied by air material; gold dashed contours mark the
PTV.
The dotted line defines the common sampling path for (b) dose and Cherenkov profiles
and (c) air-material volume fraction.
Gray shading in (b) indicates 100\% air-material cells; labels 1--3 identify corresponding locations
in (a,b).
Dose and photon counts are normalized.}
\label{fig:lung_air_dark_regions}
\end{figure}

 Figure \ref{fig:lung_air_dark_regions} tests this explanation  along a line through the  target by comparing CT anatomy, MC dose, local Cherenkov creation, and  the air-material fraction  of each scoring cell, which is determined independently from the CT material assignment and the volume overlap with the cell.

At marked positions 1 and 3, the corresponding scoring cells have an air-material volume fraction of 100\%.
Both have zero recorded Cherenkov photons but normalized doses of  0.69 and  0.73.  In contrast, the intervening tissue region around position  2, where the air-material fraction is zero, shows closely aligned normalized dose and Cherenkov profiles.  Where the air-material fraction is  intermediate, the Cherenkov profile  lies below the dose profile  by an amount that follows the air fraction.
The correspondence between the CT-derived air-material fraction and the local dose--Cherenkov discrepancy provides a consistency check on the representation of heterogeneous materials in the simulation framework.

 The low dose--Cherenkov agreement in the lung case  is therefore a property of the medium and not  of the  delivery.
In the lungs, the light  created per unit dose  depends on how much of each voxel is air, so relating local Cherenkov  creation to dose there has to be informed by the CT, and the paired distributions generated here provide that information voxel by voxel.
Beam quality did not dominate the lung result.
The same 6FFF beam quality gave a Dose--Cherenkov passing rate of 32.82\% for a static field in water, where the two quantities separate with depth,\cite{PreviousFrameworkManuscript} but  96.36\% in BODY minus lung here.
A likely reason is that arc delivery spreads the entrance paths and the normalization is taken at the target depth, which confines the spectral effect to low-dose regions where a global criterion is tolerant.
This effect was not isolated in the present analysis.

\subsection{\texorpdfstring{Statistical precision and 
numerical settings }{Statistical precision and numerical
settings}}

Across the five repeated lung simulations, the median voxelwise relative standard errors of the mean were 1.60\% for dose and 1.79\% for local Cherenkov creation counts in the PTV, and 2.42\% to 3.51\% in lung and BODY minus lung (Table \ref{tab:repeat_uncertainty}).
Because dose and photon creation are scored from the same histories, their fluctuations are expected to be correlated, which favors the Dose--Cherenkov comparison at a given number of histories.
The five realizations share the same phase-space records, so these estimates describe repeated transport under the same simulation settings and input phase space and do not include the statistical uncertainty of the phase-space source itself.

 The production cut specifies a range-based threshold for secondary-particle production.
We compared the 0.01-mm baseline with cuts of 0.1 and 1 mm in the lung case (Table \ref{tab:sensitivity_cut}).
The total deposited energy change remained below 0.01\% in the two tested cut increases, while photon counts fell by  2\% to 3\%.
At a cut of 0.1 mm, the  production threshold for electrons in soft tissue is below 0.1 MeV, well under the Cherenkov threshold of about 0.25 MeV, so the decrease cannot be attributed to a loss of light-emitting secondaries and  points to a  numerical origin. The  absolute photon yield therefore carries a numerical uncertainty of about 3\%, which is  small compared with  the  regional differences reported here.
The RD--Dose passing rate also varied with the  cut by several percentage points, without a monotonic trend.

StepFunction controls a separate aspect of transport by limiting the step length associated with continuous energy loss.
The tighter StepFunction tests  changed total deposited energy and photon  count by less than 0.01\% from the baseline (Table \ref{tab:sensitivity_step}).  The step length of continuous energy loss therefore does not explain the  cut dependence.
The reported results  use the  smallest cut tested, which is the  most detailed setting.

\subsection{\texorpdfstring{
Limitations and future development}{Limitations and future development}}
\label{sec:discussion_limitations}

 The first limitation is the optical model, which uses reference properties.
All tissue classes share one water-like refractive index, whereas measured values for most soft tissues lie between 1.38 and 1.41.\cite{Bolin1989TissueIndex} The refractive index sets the photon yield per unit track length, and a first-order Frank--Tamm estimate gives a photon yield about 5\% to 20\% higher at these values than with the  water-like table, a change in absolute yield.
The comparisons in this work use normalized distributions, in which a common scale factor cancels, so the  relative distributions and the two findings are unchanged, to first order, by a uniform change of  the  tissue index.
Differences among tissue types are a further refinement, and future studies will incorporate tissue-specific optical properties, including the  refractive index.

In lung, density follows the CT number continuously, while the refractive index takes one of two values, water-like above -950 HU and 1 below.
Aerated parenchyma contains both air and tissue within a voxel, and a yield weighted by the tissue fraction of each voxel is a possible refinement for future studies.
It would make the transition at -950 HU gradual and would not remove the decoupling in aerated lung, which arises because air receives dose and creates no light.
The decoupling therefore does not depend on where the threshold is placed, although the number of affected voxels does.
The same CT number is commonly used to quantify emphysema,\cite{Lynch2013QuantitativeCT} so the fraction of lung assigned to the air class will vary among patients.

The second limitation is the dose validation, which is a relative comparison between two calculations.
Their agreement depends on the beam and delivery model, the CT-to-material conversion, and the dose algorithm of the TPS.\cite{Chetty2007TG105,Ma2020TG157,Geurts2022MPPG5b} The larger differences in the lung case are attributed to AAA, whose accuracy decreases in low-density lung, where it overestimates the dose to small targets.\cite{Ojala2014LungSBRT,Fogliata2011AcurosXB,Lobb2022AAALimits} The dose--Cherenkov comparison is made within the simulation, from the same particle histories, and does not depend on the TPS reference.

The reported Cherenkov distributions are photon creation positions.
Light reaching a camera originates from superficial tissue and is shaped by absorption and scattering, which the present source-term results do not include. Our broader objective is to develop a complete simulation framework spanning radiation delivery, energy deposition, Cherenkov photon production, optical transport, surface emission, and detection.
Within this staged development, the CT extension establishes the anatomical setting for the subsequent transport of photons from their creation sites.
Further work will incorporate tissue-specific optical properties to model absorption, scattering, and escape at tissue boundaries,  and will extend the  scored spectral band beyond 610 nm to the red and  near-infrared wavelengths that dominate the escaping light.
In all cases, surface emission is limited to light created near the surface, within about 10 mm.\cite{Hachadorian2020BreastCherenkov} Discrepancies between local Cherenkov creation and dose at larger depth, most notably in aerated lung, are therefore expected to have limited influence on surface imaging but remain relevant to evaluating the framework in heterogeneous patient anatomy.
Additional patient cases are needed to  establish how the lung findings vary with lung density.

\section{Conclusions}
An existing Geant4 dose--Cherenkov framework was extended from a water phantom to heterogeneous phantoms constructed from patient CT images, generating paired dose and local Cherenkov distributions on a common spatial grid under the corresponding RT plans.  With a uniform tissue refractive index, local Cherenkov creation followed dose across soft tissue and bone, with 3D gamma passing rates above 99\% in  the pelvis and   96.36\% in the thorax outside the lungs.
In aerated lung the two decoupled.
Half of the irradiated lung voxels received dose and created no light, and the passing rate fell to  32.14\%.
Relating local Cherenkov creation  to dose in the  lungs therefore requires CT-informed correction. These data provide the source term for optical transport modeling and a basis  for developing and evaluating methods to predict dose from local Cherenkov data.

\clearpage

\section*{Author contributions}
Xianghuan He performed the simulations, analyzed the data, and drafted the manuscript. Changyu Sun, Yao Hao, Robert P. Thomen, Andy N. Wiles, Gregory B. Biedermann, Brian W. Pogue, and Rongxiao Zhang reviewed and revised the manuscript. All authors contributed to scientific discussions throughout the study.

\section*{Conflict of interest statement}
The authors have no relevant conflicts of interest to disclose.

\section*{Data and code availability}
Requests for the simulation results and the custom simulation and analysis code may be directed to the corresponding author. Access to patient CT images and radiotherapy planning data is subject to institutional approval and patient privacy safeguards. Access to third-party phase-space files is subject to the provider’s terms.
\clearpage

\FloatBarrier
\begingroup
\setlength{\floatsep}{18pt}
\setlength{\intextsep}{18pt}
\setlength{\textfloatsep}{18pt}
\section*{\texorpdfstring{Appendix: Supplementary tables}{Appendix: Supplementary tables}}
\setcounter{figure}{0}
\setcounter{table}{0}
\renewcommand{\thefigure}{S\arabic{figure}}
\renewcommand{\thetable}{S\arabic{table}}
\renewcommand{\theHfigure}{S\arabic{figure}}
\renewcommand{\theHtable}{S\arabic{table}}

\begingroup\footnotesize\setlength{\baselineskip}{10pt}
\setlength{\LTcapwidth}{\textwidth}
\setlength{\LTpost}{2pt}
\setlength{\tabcolsep}{4pt}\renewcommand{\arraystretch}{1.05}
\begin{longtable}{p{3.0cm}p{3.1cm}p{3.2cm}p{5.5cm}}
\caption{HU--density reference points and the complete material reference. Part A gives  29 interpolation points and the material selected at each listed density; Part B gives all 25 material identifiers, their density intervals, and every nonzero elemental mass fraction (\%).\cite{GAMOS70Tables}
Rows in Part B correspond to material classes 00--24 in Figure~\ref{fig:material_mapping}.}\label{tab:hu_density}\\
\toprule\multicolumn{4}{l}{\textbf{A. HU--density reference points}}\\
HU & Density (g\,cm$^{-3}$) & \multicolumn{2}{l}{Reference material (composition in Part B)}\\\midrule
\endfirsthead
\multicolumn{4}{l}{Table \thetable\ continued}\\\toprule
\endhead
\midrule\multicolumn{4}{r}{Continued on next page}\\\endfoot
\bottomrule\endlastfoot
-1024 & 0.00121 & \multicolumn{2}{l}{\texttt{Sch\_-1000\_-950}}\\
-1000 & 0.00121 & \multicolumn{2}{l}{\texttt{Sch\_-1000\_-950}}\\
-950 & 0.052695033 & \multicolumn{2}{l}{\texttt{Sch\_-950\_-120}}\\
-120 & 0.907346585 & \multicolumn{2}{l}{\texttt{Sch\_-120\_-83}}\\
-83 & 0.943881 & \multicolumn{2}{l}{\texttt{Sch\_-83\_-52}}\\
-53 & 0.970671 & \multicolumn{2}{l}{\texttt{Sch\_-52\_-22}}\\
-23 & 0.997461 & \multicolumn{2}{l}{\texttt{Sch\_-22\_8}}\\
7 & 1.0226975 & \multicolumn{2}{l}{\texttt{Sch\_-22\_8}}\\
18 & 1.027656 & \multicolumn{2}{l}{\texttt{Sch\_8\_18}}\\
23 & 1.0302515 & \multicolumn{2}{l}{\texttt{Sch\_8\_18}}\\
80 & 1.08044 & \multicolumn{2}{l}{\texttt{Sch\_80\_120}}\\
100 & 1.09805 & \multicolumn{2}{l}{\texttt{Sch\_80\_120}}\\
120 & 1.11566 & \multicolumn{2}{l}{\texttt{Sch\_120\_200}}\\
200 & 1.1354 & \multicolumn{2}{l}{\texttt{Sch\_200\_300}}\\
300 & 1.1946 & \multicolumn{2}{l}{\texttt{Sch\_300\_400}}\\
400 & 1.2538 & \multicolumn{2}{l}{\texttt{Sch\_400\_500}}\\
500 & 1.313 & \multicolumn{2}{l}{\texttt{Sch\_500\_600}}\\
600 & 1.3722 & \multicolumn{2}{l}{\texttt{Sch\_600\_700}}\\
700 & 1.4314 & \multicolumn{2}{l}{\texttt{Sch\_700\_800}}\\
800 & 1.4906 & \multicolumn{2}{l}{\texttt{Sch\_800\_900}}\\
900 & 1.5498 & \multicolumn{2}{l}{\texttt{Sch\_900\_1000}}\\
1000 & 1.609 & \multicolumn{2}{l}{\texttt{Sch\_1000\_1100}}\\
1100 & 1.6682 & \multicolumn{2}{l}{\texttt{Sch\_1100\_1200}}\\
1200 & 1.7274 & \multicolumn{2}{l}{\texttt{Sch\_1200\_1300}}\\
1300 & 1.7866 & \multicolumn{2}{l}{\texttt{Sch\_1300\_1400}}\\
1400 & 1.8458 & \multicolumn{2}{l}{\texttt{Sch\_1400\_1500}}\\
1500 & 1.905 & \multicolumn{2}{l}{\texttt{Sch\_1500\_1600}}\\
1600 & 1.9642 & \multicolumn{2}{l}{\texttt{G4\_Fe}}\\
5000 & 3.977 & \multicolumn{2}{l}{\texttt{G4\_Fe}}\\
\midrule\multicolumn{4}{l}{\textbf{B. Material intervals and full elemental composition}}\\
Reference material & Density interval (g\,cm$^{-3}$) & \multicolumn{2}{l}{Elemental mass fractions (\%)}\\\midrule
\texttt{Sch\_-1000\_-950} & [0, 0.052695033) & \multicolumn{2}{p{8.9cm}}{N 75.5, O 23.2, Ar 1.3}\\
\texttt{Sch\_-950\_-120} & [0.052695033, 0.907346585) & \multicolumn{2}{p{8.9cm}}{H 10.3, C 10.5, N 3.1, O 74.9, Na 0.2, P 0.2, S 0.3, Cl 0.3, K 0.2}\\
\texttt{Sch\_-120\_-83} & [0.907346585, 0.943881) & \multicolumn{2}{p{8.9cm}}{H 11.6, C 68.1, N 0.2, O 19.8, Na 0.1, S 0.1, Cl 0.1}\\
\texttt{Sch\_-83\_-52} & [0.943881, 0.970671) & \multicolumn{2}{p{8.9cm}}{H 11.3, C 56.7, N 0.9, O 30.8, Na 0.1, S 0.1, Cl 0.1}\\
\texttt{Sch\_-52\_-22} & [0.970671, 0.997461) & \multicolumn{2}{p{8.9cm}}{H 11, C 45.8, N 1.5, O 41.1, Na 0.1, P 0.1, S 0.2, Cl 0.2}\\
\texttt{Sch\_-22\_8} & [0.997461, 1.024251) & \multicolumn{2}{p{8.9cm}}{H 10.8, C 35.6, N 2.2, O 50.9, P 0.1, S 0.2, Cl 0.2}\\
\texttt{Sch\_8\_18} & [1.024251, 1.030502) & \multicolumn{2}{p{8.9cm}}{H 10.6, C 28.4, N 2.6, O 57.8, Na 0.1, S 0.2, Cl 0.2, Ar 0.1}\\
\texttt{Sch\_19\_80} & [1.030502, 1.08044) & \multicolumn{2}{p{8.9cm}}{H 10.3, C 13.4, N 3, O 72.3, Na 0.2, P 0.2, S 0.2, Cl 0.2, K 0.2}\\
\texttt{Sch\_80\_120} & [1.08044, 1.11566) & \multicolumn{2}{p{8.9cm}}{H 9.4, C 20.7, N 6.2, O 62.2, Na 0.6, S 0.6, Cl 0.3}\\
\texttt{Sch\_120\_200} & [1.11566, 1.1354) & \multicolumn{2}{p{8.9cm}}{H 9.5, C 45.5, N 2.5, O 35.5, Na 0.1, P 2.1, S 0.1, Cl 0.1, K 0.1, Ca 4.5}\\
\texttt{Sch\_200\_300} & [1.1354, 1.1946) & \multicolumn{2}{p{8.9cm}}{H 8.9, C 42.3, N 2.7, O 36.3, Na 0.1, P 3, S 0.1, Cl 0.1, K 0.1, Ca 6.4}\\
\texttt{Sch\_300\_400} & [1.1946, 1.2538) & \multicolumn{2}{p{8.9cm}}{H 8.2, C 39.1, N 2.9, O 37.2, Na 0.1, P 3.9, S 0.1, Cl 0.1, K 0.1, Ca 8.3}\\
\texttt{Sch\_400\_500} & [1.2538, 1.313) & \multicolumn{2}{p{8.9cm}}{H 7.6, C 36.1, N 3, O 38, Na 0.1, Mg 0.1, P 4.7, S 0.2, Cl 0.1, Ca 10.1}\\
\texttt{Sch\_500\_600} & [1.313, 1.3722) & \multicolumn{2}{p{8.9cm}}{H 7.1, C 33.5, N 3.2, O 38.7, Na 0.1, Mg 0.1, P 5.4, S 0.2, Ca 11.7}\\
\texttt{Sch\_600\_700} & [1.3722, 1.4314) & \multicolumn{2}{p{8.9cm}}{H 6.6, C 31, N 3.3, O 39.4, Na 0.1, Mg 0.1, P 6.1, S 0.2, Ca 13.2}\\
\texttt{Sch\_700\_800} & [1.4314, 1.4906) & \multicolumn{2}{p{8.9cm}}{H 6.1, C 28.7, N 3.5, O 40, Na 0.1, Mg 0.1, P 6.7, S 0.2, Ca 14.6}\\
\texttt{Sch\_800\_900} & [1.4906, 1.5498) & \multicolumn{2}{p{8.9cm}}{H 5.6, C 26.5, N 3.6, O 40.5, Na 0.1, Mg 0.2, P 7.3, S 0.3, Ca 15.9}\\
\texttt{Sch\_900\_1000} & [1.5498, 1.609) & \multicolumn{2}{p{8.9cm}}{H 5.2, C 24.6, N 3.7, O 41.1, Na 0.1, Mg 0.2, P 7.8, S 0.3, Ca 17}\\
\texttt{Sch\_1000\_1100} & [1.609, 1.6682) & \multicolumn{2}{p{8.9cm}}{H 4.9, C 22.7, N 3.8, O 41.6, Na 0.1, Mg 0.2, P 8.3, S 0.3, Ca 18.1}\\
\texttt{Sch\_1100\_1200} & [1.6682, 1.7274) & \multicolumn{2}{p{8.9cm}}{H 4.5, C 21, N 3.9, O 42, Na 0.1, Mg 0.2, P 8.8, S 0.3, Ca 19.2}\\
\texttt{Sch\_1200\_1300} & [1.7274, 1.7866) & \multicolumn{2}{p{8.9cm}}{H 4.2, C 19.4, N 4, O 42.5, Na 0.1, Mg 0.2, P 9.2, S 0.3, Ca 20.1}\\
\texttt{Sch\_1300\_1400} & [1.7866, 1.8458) & \multicolumn{2}{p{8.9cm}}{H 3.9, C 17.9, N 4.1, O 42.9, Na 0.1, Mg 0.2, P 9.6, S 0.3, Ca 21}\\
\texttt{Sch\_1400\_1500} & [1.8458, 1.905) & \multicolumn{2}{p{8.9cm}}{H 3.6, C 16.5, N 4.2, O 43.2, Na 0.1, Mg 0.2, P 10, S 0.3, Ca 21.9}\\
\texttt{Sch\_1500\_1600} & [1.905, 1.9642) & \multicolumn{2}{p{8.9cm}}{H 3.4, C 15.5, N 4.2, O 43.5, Na 0.1, Mg 0.2, P 10.3, S 0.3, Ca 22.5}\\
\texttt{G4\_Fe} & [1.9642, $\infty$) & \multicolumn{2}{p{8.9cm}}{Fe 100}\\
\end{longtable}
\endgroup

\begin{table}[!htbp]
\centering
\caption{Production-cut sensitivity in the lung RT plan, with StepFunction fixed at $(0.2,0.1\ \mathrm{mm})$.
The 0.01-mm row is the baseline; changes in total deposited energy $E$ and Cherenkov photon count $C$ are relative to this row, and $C/E$ is the photon yield per deposited energy. Local Cherenkov counts cover 300--610 nm (2.034--4.136 eV).}\label{tab:sensitivity_cut}
\begingroup\small\setlength{\baselineskip}{12pt}
\setlength{\tabcolsep}{4pt}\renewcommand{\arraystretch}{1.2}
\begin{tabular}{lrrrr}\toprule
\shortstack{Cut\\(mm)} & \shortstack{Deposited energy\\change (\%)} & \shortstack{Photon count\\change (\%)} & \shortstack{$C/E$\\(photons/MeV)} & \shortstack{RD--Dose\\$\gamma$ passing rate (\%)}\\\midrule
0.01 & --- & --- & 99.00 & 87.02 \\
0.10 & +0.007 & -2.21 & 96.81 & 80.21 \\
1.00 & +0.009 & -2.80 & 96.22 & 90.63 \\
\bottomrule\end{tabular}
\endgroup
\end{table}

\begin{table}[!htbp]
\centering
\caption{StepFunction sensitivity in the lung RT plan, with production cut fixed at 0.01 mm; settings give the range fraction and final range.
The first row is the baseline; changes in total deposited energy $E$ and Cherenkov photon count $C$ are relative to this row, and $C/E$ is the photon yield per deposited energy.}\label{tab:sensitivity_step}
\begingroup\small\setlength{\baselineskip}{12pt}
\setlength{\tabcolsep}{3.5pt}\renewcommand{\arraystretch}{1.2}
\begin{tabular}{lrrrr}\toprule
\shortstack{StepFunction\\(fraction, mm)} & \shortstack{Deposited energy\\change (\%)} & \shortstack{Photon count\\change (\%)} & \shortstack{$C/E$\\(photons/MeV)} & \shortstack{RD--Dose\\$\gamma$ passing rate (\%)}\\\midrule
(0.20, 0.10) & --- & --- & 99.00 & 87.02 \\
(0.10, 0.05) & +0.0002 & +0.0057 & 99.01 & 87.35 \\
(0.05, 0.025) & -0.0012 & -0.0012 & 99.00 & 87.51 \\
\bottomrule\end{tabular}
\endgroup
\end{table}

\begin{table}[!htbp]
\centering
\caption{Four normalization anchors for RD--Dose comparison in prostate and lung; each distribution uses its own anchor, with PTV $D_{50}$ and $D_{95}$ calculated as the median and fifth-percentile doses over all PTV cells, including zeros.\cite{ICRU83}
All numerical entries are percentages; $\gamma$ columns give 3D gamma passing rates, and $\Delta s$ gives the MC/RD scale change relative to sphere normalization (bold marks the largest $|\Delta s|$ in each group).
PTV mean signed error (bias, MC minus RD) and root mean square error (RMSE) are relative to the RD peak on the original sphere scale after rescaling MC.}
\label{tab:normalization_comparison}
\begingroup\small\setlength{\baselineskip}{12pt}
\setlength{\tabcolsep}{7pt}\renewcommand{\arraystretch}{1.12}
\begin{tabular}{lrrrrr}\toprule
Anchor & $\Delta s$ & Full-volume $\gamma$ & PTV $\gamma$ & PTV bias & PTV RMSE\\
\midrule
\multicolumn{6}{l}{\textit{Prostate}}\\
Sphere mean & 0.00 & 97.39 & 96.85 & -0.53 & 5.71\\
PTV mean & +0.57 & 97.78 & 96.65 & 0.00 & 5.72\\
PTV $D_{50}$ & -0.07 & 97.34 & 96.87 & -0.59 & 5.71\\
{\bfseries\boldmath PTV $D_{95}$} & {\bfseries\boldmath +9.05} & {\bfseries\boldmath 98.11} & {\bfseries\boldmath 48.87} & {\bfseries\boldmath +7.78} & {\bfseries\boldmath 10.00}\\
\addlinespace[3pt]
\multicolumn{6}{l}{\textit{Lung}}\\
Sphere mean & 0.00 & 87.02 & 80.12 & -3.19 & 4.89\\
PTV mean & +4.52 & 93.52 & 86.92 & 0.00 & 3.86\\
{\bfseries\boldmath PTV $D_{50}$} & {\bfseries\boldmath +7.00} & {\bfseries\boldmath 94.02} & {\bfseries\boldmath 80.48} & {\bfseries\boldmath +1.75} & {\bfseries\boldmath 4.36}\\
PTV $D_{95}$ & +5.67 & 93.93 & 84.31 & +0.81 & 4.00\\
\addlinespace[3pt]
\bottomrule\end{tabular}
\endgroup
\end{table}

\FloatBarrier
\endgroup

\clearpage
\section*{Figure captions}

\Needspace{5\baselineskip}
\noindent\textbf{Figure 1.} Overview of CT-based phantom construction and paired
dose--Cherenkov data generation, illustrated with patient CT data and corresponding Monte Carlo
results from the lung case studied here. From left to right, the workflow shows the
conversion of CT images into voxel density and material maps for
constructing the heterogeneous phantom. The density and phantom renderings
show the same selected contiguous CT slab. The right panels
show normalized dose and
local Cherenkov photon-count distributions simulated under the 
corresponding RT plan.\par

\Needspace{5\baselineskip}
\noindent\textbf{Figure 2.} HU-to-density mapping and reference materials before density averaging and BODY override. (A) Open circles mark the 29 HU--density reference points; the solid line shows piecewise linear interpolation. (B) Density intervals for the 25 classes, including the lower bound and excluding the upper bound. (C) Elemental mass fractions summing to 100\% per class; bold labels identify the largest fraction. Other comprises Na, Mg, S, Cl, Ar, and K. Colors in (B) identify material groups; colors in (C) identify elements. Class IDs do not identify organs. See Table~\ref{tab:hu_density} for numerical details.\par

\Needspace{5\baselineskip}
\noindent\textbf{Figure 3.} Cumulative dose--volume histograms (DVHs) and Cherenkov--volume histograms (CVHs) for the prostate and lung cases. Panels (a,c) compare RD and MC DVHs; panels (b,d) compare local Cherenkov CVHs with the corresponding MC DVHs. Colors identify RTSTRUCT regions; solid, long-dashed, and dotted lines denote RD, MC dose, and local Cherenkov creation counts, respectively. Each field is normalized. BODY minus lung refers to the body region excluding both lungs.\par

\Needspace{5\baselineskip}
\noindent\textbf{Figure 4.} Prostate distributions on the selected X--Y plane with the largest GTV cross-section.
Rows show (a) an  overview and (b)  PTV. Columns show CT, normalized RD, dose, Cherenkov creation counts, and the RD--Dose and Dose--Cherenkov representative-plane 2D gamma maps (3\%/3 mm, 10\% reference threshold).
In-panel percentages give the gamma passing rates for the displayed plane or region.\par

\Needspace{5\baselineskip}
\noindent\textbf{Figure 5.} Lung distributions on the selected X--Y plane with the largest GTV cross-section.
Rows show (a) an overview, (b)  PTV, (c)  lung, and (d)  BODY minus lung.
Columns show CT, normalized RD, dose, Cherenkov creation counts, and the RD--Dose and Dose--Cherenkov representative-plane 2D gamma maps (3\%/3 mm, 10\% reference threshold).
In-panel percentages give the gamma passing rates for the displayed plane or region.\par

\Needspace{5\baselineskip}
\noindent\textbf{Figure 6.} Normalized profiles along the patient X, Y, and Z axes through the RD global maximum for (a) prostate and (b) lung. Solid lines show RD,  dose (Dose), and local Cherenkov creation counts (Ch). Dashed lines show the difference profiles, Ch minus Dose and RD minus Dose on the right axes. The lung profiles focus on the right lung, where the target is located. The X display excludes the left lung and includes a boundary margin; the Y and Z sampling lines pass through the right lung and retain their full ranges.\par

\Needspace{5\baselineskip}
\noindent\textbf{Figure 7.} Relative standard errors of the mean MC dose and local Cherenkov distributions from five simulations of the lung RT plan. The maps show the X--Y plane through the RD global maximum and include BODY voxels with RD dose at least 10\% of its maximum. Black and orange contours indicate PTV and lung, respectively; gray marks undefined relative standard errors at zero means. The color scale is capped at 15\%.\par

\Needspace{5\baselineskip}
\noindent\textbf{Figure 8.} Ratio of normalized local Cherenkov photon counts to normalized MC dose versus mean voxel density for the prostate and lung cases. Solid curves show the median values across voxels within each density bin; shading spans the 25th--75th percentiles. Lower panels show voxel counts on a logarithmic scale. Shading represents spatial variation among voxels.\par

\Needspace{5\baselineskip}
\noindent\textbf{Figure 9.} Dose, local Cherenkov
creation, and air-material distribution
in the lung case.
(a) CT,  dose, and  Cherenkov maps on the X--Y plane through the RD global maximum.
Cyan contours mark cells fully occupied by air material; gold dashed contours mark the
PTV.
The dotted line defines the common sampling path for (b) dose and Cherenkov profiles
and (c) air-material volume fraction.
Gray shading in (b) indicates 100\% air-material cells; labels 1--3 identify corresponding locations
in (a,b).
Dose and photon counts are normalized.\par


\clearpage
\begin{thebibliography}{99}

\bibitem{Hachadorian2020BreastCherenkov}

Hachadorian RL, Bruza P, Jermyn M, Gladstone DJ, Pogue BW, Jarvis LA. Imaging radiation dose in breast radiotherapy by X-ray CT calibration of Cherenkov light. \emph{Nat Commun}. 2020;11(1):2298. doi:\href{https://doi.org/10.1038/s41467-020-16031-z}{\nolinkurl{10.1038/s41467-020-16031-z}}

\bibitem{Glaser2014CherenkovDose}

Glaser AK, Zhang R, Gladstone DJ, Pogue BW. Optical dosimetry of radiotherapy beams using Cherenkov radiation: the relationship between light emission and dose. \emph{Phys Med Biol}. 2014;59(14):3789-3811. doi:\href{https://doi.org/10.1088/0031-9155/59/14/3789}{\nolinkurl{10.1088/0031-9155/59/14/3789}}

\bibitem{Zlateva2019Formalism}

Zlateva Y, Muir BR, El Naqa I, Seuntjens JP. Cherenkov emission-based external radiotherapy dosimetry: I. Formalism and feasibility. \emph{Med Phys}. 2019;46(5):2370-2382. doi:\href{https://doi.org/10.1002/mp.13414}{\nolinkurl{10.1002/mp.13414}}

\bibitem{PreviousFrameworkManuscript}

He X, Sun C, Wiles AN, et al. From Radiotherapy Dataset to Cherenkov Dose Map: A Digital Linac Monte Carlo Simulation Pipeline. \emph{arXiv}. Preprint posted online 2026. doi:\href{https://doi.org/10.48550/arXiv.2611.01408}{\nolinkurl{10.48550/arXiv.2611.01408}}

\bibitem{Schneider1996Calibration}

Schneider U, Pedroni E, Lomax A. The calibration of CT Hounsfield units for radiotherapy treatment planning. \emph{Phys Med Biol}. 1996;41(1):111-124. doi:\href{https://doi.org/10.1088/0031-9155/41/1/009}{\nolinkurl{10.1088/0031-9155/41/1/009}}

\bibitem{Schneider2000Tissue}

Schneider W, Bortfeld T, Schlegel W. Correlation between CT numbers and tissue parameters needed for Monte Carlo simulations of clinical dose distributions. \emph{Phys Med Biol}. 2000;45(2):459-478. doi:\href{https://doi.org/10.1088/0031-9155/45/2/314}{\nolinkurl{10.1088/0031-9155/45/2/314}}

\bibitem{Vanderstraeten2007CT}

Vanderstraeten B, Chin PW, Fix M, et al. Conversion of CT numbers into tissue parameters for Monte Carlo dose calculations: a multi-centre study. \emph{Phys Med Biol}. 2007;52(3):539-562. doi:\href{https://doi.org/10.1088/0031-9155/52/3/001}{\nolinkurl{10.1088/0031-9155/52/3/001}}

\bibitem{Dubal2022ThyroidCherenkov}

Dubal J, Arce P, South C, Florescu L. Cherenkov light emission in molecular radiation therapy of the thyroid and its application to dosimetry. \emph{Biomed Opt Express}. 2022;13(4):2431-2449. doi:\href{https://doi.org/10.1364/BOE.448139}{\nolinkurl{10.1364/BOE.448139}}

\bibitem{Agostinelli2003Geant4}

Agostinelli S, Allison J, Amako K, et al. Geant4---a simulation toolkit. \emph{Nucl Instrum Methods Phys Res A}. 2003;506(3):250-303. doi:\href{https://doi.org/10.1016/S0168-9002(03)01368-8}{\nolinkurl{10.1016/S0168-9002(03)01368-8}}

\bibitem{Sechopoulos2018TG268}

Sechopoulos I, Rogers DWO, Bazalova-Carter M, et al. RECORDS: improved Reporting of montE CarlO RaDiation transport Studies: Report of the AAPM Research Committee Task Group 268. \emph{Med Phys}. 2018;45(1):e1-e5. doi:\href{https://doi.org/10.1002/mp.12702}{\nolinkurl{10.1002/mp.12702}}

\bibitem{DICOM_ImagePlane}

DICOM Standards Committee. DICOM PS3.3: Image Plane Module, Section C.7.6.2. Accessed October 23, 2026. \url{https://dicom.nema.org/medical/dicom/current/output/chtml/part03/sect_C.7.6.2.html}

\bibitem{Geant4_MaterialPhantom1132}

Geant4 Collaboration. G4Material and G4PhantomParameterisation source code. Geant4 source distribution, version 11.3.2. Accessed October 23, 2026. \url{https://github.com/Geant4/geant4/tree/v11.3.2/source}

\bibitem{GAMOS70Tables}

GAMOS Collaboration. GAMOS 7.0: Schneider material tables and DICOM conversion implementation. Software distribution inspected October 26, 2026 (dicom.Schneider.mdat, Schneider\_HU.geom, DicomReaderCT.cc, and GmReadPhantomGeometry.cc). Online DICOM documentation, version 6.2.0. \url{https://fismed.ciemat.es/GAMOS/GAMOS_doc/GAMOS.6.2.0/html/DICOM/DICOM.html}

\bibitem{Constantin2011TrueBeam}

Constantin M, Perl J, LoSasso T, et al. Modeling the TrueBeam linac using a CAD to Geant4 geometry implementation: dose and IAEA-compliant phase space calculations. \emph{Med Phys}. 2011;38(7):4018-4024. doi:\href{https://doi.org/10.1118/1.3598439}{\nolinkurl{10.1118/1.3598439}}

\bibitem{Geant4_ProductionCuts}

Geant4 Collaboration. Book for application developers: Production threshold versus tracking cut. Version 11.4. Accessed October 27, 2026. \url{https://geant4.web.cern.ch/documentation/dev/bfad_html/ForApplicationDevelopers/TrackingAndPhysics/thresholdVScut.html}

\bibitem{Rodrigues2015TrueBeamElectron}

Rodrigues A, Sawkey D, Yin FF, Wu Q. A Monte Carlo simulation framework for electron beam dose calculations using Varian phase space files for TrueBeam linacs. \emph{Med Phys}. 2015;42(5):2389-2403. doi:\href{https://doi.org/10.1118/1.4916896}{\nolinkurl{10.1118/1.4916896}}

\bibitem{Bonfrate2025FLASHMinibeam}

Bonfrate A, Ronga MG, Patriarca A, Heinrich S, De Marzi L. Monte Carlo modeling of a commercial machine and experimental setup for FLASH-minibeam irradiations with electrons. \emph{Med Phys}. 2025;52(2):1224-1234. doi:\href{https://doi.org/10.1002/mp.17492}{\nolinkurl{10.1002/mp.17492}}

\bibitem{Geant4_EnergyLoss}

Geant4 Collaboration. Physics reference manual: Mean energy loss. Version 11.4. Version 11.3.2 was used for the simulations. Accessed October 27, 2026. \url{https://geant4.web.cern.ch/documentation/dev/prm_html/PhysicsReferenceManual/electromagnetic/energy_loss/enloss.html}

\bibitem{Low1998Gamma}

Low DA, Harms WB, Mutic S, Purdy JA. A technique for the quantitative evaluation of dose distributions. \emph{Med Phys}. 1998;25(5):656-661. doi:\href{https://doi.org/10.1118/1.598248}{\nolinkurl{10.1118/1.598248}}

\bibitem{DICOM_CT}

DICOM Standards Committee. DICOM PS3.3: CT Image Module, Section C.8.2.1. Accessed October 23, 2026. \url{https://dicom.nema.org/medical/dicom/current/output/chtml/part03/sect_C.8.2.html}

\bibitem{Geant4_OpNovice1132}

Geant4 Collaboration. OpNoviceDetectorConstruction.cc: Optical example material properties. Geant4 source distribution, version 11.3.2. Source of the numerical water-like optical table. Accessed October 23, 2026. \url{https://github.com/Geant4/geant4/blob/v11.3.2/examples/extended/optical/OpNovice/src/OpNoviceDetectorConstruction.cc}

\bibitem{DICOM_RTDose}

DICOM Standards Committee. DICOM PS3.3: RT Dose Module, Section C.8.8.3. Accessed October 26, 2026. \url{https://dicom.nema.org/medical/dicom/current/output/chtml/part03/sect_C.8.8.3.html}

\bibitem{Geant4_OpticalProcesses}

Geant4 Collaboration. Book for application developers: Optical photon processes and Cerenkov effect. Version 11.4. Accessed October 26, 2026. \url{https://geant4.web.cern.ch/documentation/dev/bfad_html/ForApplicationDevelopers/TrackingAndPhysics/physicsProcess.html\#cerenkov-effect}

\bibitem{Bolin1989TissueIndex}

Bolin FP, Preuss LE, Taylor RC, Ference RJ. Refractive index of some mammalian tissues using a fiber optic cladding method. \emph{Appl Opt}. 1989;28:2297-2303. doi:\href{https://doi.org/10.1364/AO.28.002297}{\nolinkurl{10.1364/AO.28.002297}}

\bibitem{Lynch2013QuantitativeCT}

Lynch DA, Al-Qaisi MA. Quantitative computed tomography in chronic obstructive pulmonary disease. \emph{J Thorac Imaging}. 2013;28:284-290. doi:\href{https://doi.org/10.1097/RTI.0b013e318298733c}{\nolinkurl{10.1097/RTI.0b013e318298733c}}

\bibitem{Chetty2007TG105}

Chetty IJ, Curran B, Cygler JE, et al. Report of the AAPM Task Group No. 105: Issues associated with clinical implementation of Monte Carlo-based photon and electron external beam treatment planning. \emph{Med Phys}. 2007;34(12):4818-4853. doi:\href{https://doi.org/10.1118/1.2795842}{\nolinkurl{10.1118/1.2795842}}

\bibitem{Ma2020TG157}

Ma CMC, Chetty IJ, Deng J, et al. Beam modeling and beam model commissioning for Monte Carlo dose calculation-based radiation therapy treatment planning: Report of AAPM Task Group 157. \emph{Med Phys}. 2020;47(1):e1-e18. doi:\href{https://doi.org/10.1002/mp.13898}{\nolinkurl{10.1002/mp.13898}}

\bibitem{Geurts2022MPPG5b}

Geurts MW, Jacqmin DJ, Jones LE, et al. AAPM MEDICAL PHYSICS PRACTICE GUIDELINE 5.b: Commissioning and QA of treatment planning dose calculations-Megavoltage photon and electron beams. \emph{J Appl Clin Med Phys}. 2022;23(9):e13641. doi:\href{https://doi.org/10.1002/acm2.13641}{\nolinkurl{10.1002/acm2.13641}}

\bibitem{Ojala2014LungSBRT}

Ojala JJ, Kapanen MK, Hyödynmaa SJ, Wigren TK, Pitkänen MA. Performance of dose calculation algorithms from three generations in lung SBRT: comparison with full Monte Carlo-based dose distributions. \emph{J Appl Clin Med Phys}. 2014;15:4-18. doi:\href{https://doi.org/10.1120/jacmp.v15i2.4662}{\nolinkurl{10.1120/jacmp.v15i2.4662}}

\bibitem{Fogliata2011AcurosXB}

Fogliata A, Nicolini G, Clivio A, Vanetti E, Cozzi L. Dosimetric evaluation of Acuros XB Advanced Dose Calculation algorithm in heterogeneous media. \emph{Radiat Oncol}. 2011;6:82. doi:\href{https://doi.org/10.1186/1748-717X-6-82}{\nolinkurl{10.1186/1748-717X-6-82}}

\bibitem{Lobb2022AAALimits}

Lobb E, Plypoo A. Limits for the therapeutic application of the analytical anisotropic algorithm in the context of ablative lung radiotherapy near the minima of lung density and tumor size. \emph{J Appl Clin Med Phys}. 2022;23:e13634. doi:\href{https://doi.org/10.1002/acm2.13634}{\nolinkurl{10.1002/acm2.13634}}

\bibitem{ICRU83}

International Commission on Radiation Units and Measurements. ICRU Report 83: Prescribing, recording, and reporting photon-beam intensity-modulated radiation therapy (IMRT). \emph{J ICRU}. 2010;10(1):1-106.

\end{thebibliography}
\end{document}